\documentclass[10pt]{article}

\usepackage[utf8]{inputenc}
\usepackage[T1]{fontenc}

\usepackage{url}
\usepackage{booktabs}
\usepackage{amsfonts}
\usepackage{nicefrac}
\usepackage{microtype}
\usepackage{fullpage}
\usepackage{mathtools}
\usepackage{xcolor}
\usepackage{amssymb}
\usepackage{amsmath,amsthm}

\usepackage{enumitem}

\usepackage{colortbl}
\definecolor{DarkBlue}{RGB}{22,54,93}

\usepackage[numbers]{natbib}
\usepackage{graphicx}
\usepackage{subfigure}
\usepackage{adjustbox}
\usepackage{threeparttable}

\theoremstyle{plain}
\newtheorem{theorem}{Theorem}[section]
\newtheorem{proposition}[theorem]{Proposition}
\newtheorem{lemma}[theorem]{Lemma}
\newtheorem{corollary}[theorem]{Corollary}
\theoremstyle{definition}

\newtheorem{remark}[theorem]{Remark}

\usepackage[textsize=tiny]{todonotes}

\allowdisplaybreaks[4]

\date{}
\author{
  Songtao Feng\thanks{\small Department of Electronic Engineering and Information Science, University of Science and Technology of China, Hefei 230026, China. E-mail: \texttt{fst@ustc.edu.cn}.},
  \quad Chen Gong\thanks{\small Department of Electronic Engineering and Information Science, University of Science and Technology of China, Hefei 230026, China. E-mail: \texttt{cgong821@ustc.edu.cn}.},
  \quad Wenyi Zhang\thanks{\small Department of Electronic Engineering and Information Science, University of Science and Technology of China, Hefei 230026, China. E-mail: \texttt{wenyizha@ustc.edu.cn}.}
}

 \definecolor{DarkBlue}{RGB}{22,54,93}

\usepackage{mathrsfs}

\usepackage{bm}

 \theoremstyle{plain}

 \newcommand{\Rb}{\mathbb{R}}

 \newcommand{\Fb}{\mathbb{F}}
 \newcommand{\Zb}{\mathbb{Z}}

 \newcommand{\Eb}{\mathbb{E}}

 \newcommand{\Ccc}{\mathfrak{C}}
 \newcommand{\Cc}{\mathcal{C}}
 \newcommand{\Ec}{\mathcal{E}}
 
 \newcommand{\Uc}{\mathcal{U}}
 \newcommand{\Sc}{\mathcal{S}}

 \newcommand{\Gc}{\mathcal{G}}

 \newcommand{\Vc}{\mathcal{V}}

 \newcommand{\URM}[1]{\left(\mathrm{\uppercase\expandafter{\romannumeral#1}}\right)}

\allowdisplaybreaks[4]

\makeatletter
\newcommand{\uset}[3][0ex]{
  \mathrel{\mathop{#3}\limits_{
    \vbox to#1{\kern -5\ex@
    \hbox{$#2$}\vss}}}}
\makeatother

\allowdisplaybreaks[4]

\title{Age of Information in MIMO Broadcast Channels:\\A Finite-State Characterization}

\usepackage{array,placeins,float,lmodern}
\usepackage[colorlinks=true]{hyperref}
\usepackage{cleveref}
\crefname{assumption}{assumption}{assumptions}
\newcommand{\Dstar}{\Delta^*}

\newcommand{\ind}{\mathbf1}

\newcommand{\conversesubsection}[1]{\subsubsection{{#1}}}

\newcommand{\appendixsection}[1]{%
  \let\savedaddcontentsline\addcontentsline
  \renewcommand{\addcontentsline}[3]{%
    \savedaddcontentsline{##1}{##2}{\appendixname~\thesection.\space #1}}%
  \section{#1}%
  \let\addcontentsline\savedaddcontentsline
}
\hypersetup{pdftitle={Age of Information in MIMO Broadcast Channels: A Finite-State Characterization},pdfauthor={Songtao Feng, Chen Gong, Wenyi Zhang},linkcolor=black,citecolor=black,urlcolor=black}

\makeatletter
\newcommand{\bstctlcite}[1]{\if@filesw\immediate\write\@auxout{\string\citation{#1}}\fi}
\makeatother
\begin{document}
\bstctlcite{aoiBST}
\maketitle

\begin{abstract}
In this paper, we consider a status updating system where a transmitter serves multiple users over a noiseless multiple-input multiple-output broadcast channel. Each source generates an update in every slot, whereas transmitting an update may take several slots. Our objective is to minimize the summed average age of information (AoI) over all payload-independent causal linear precoding policies. Assuming that the stacked channel matrix for each nonempty subset of users has full rank over a common field, we show that integral allocations of raw symbols can meet any finite set of packet deadlines achievable by linear precoding. For each user, it suffices to track its AoI and the age and remaining size of at most one unfinished update. For arbitrary numbers of users and antennas and any common update size, we derive an explicit age cap that preserves the optimum. The cap is polynomial in the numerical system parameters. The minimum summed average AoI equals the minimum cycle mean of the resulting finite graph and is attained by repeating the corresponding allocations after initialization. We further bound the finite-horizon approximation error and show that a period polynomial in the numerical system parameters and the inverse accuracy suffices for near-optimality. We derive structural lower bounds and construct optimal schedules for a family of systems with arbitrarily large minimum update durations. We also exhibit an optimal two-user schedule in which one user decodes a later-generated update before the other decodes an earlier one.
\end{abstract}

\begingroup
\linespread{1.08}\selectfont
\tableofcontents
\endgroup
\clearpage

\section{Introduction}\label{sec:introduction}
In many applications such as wireless monitoring and real-time control, a user relies on status updates from a remote source to keep track of a time-varying process. The age of information (AoI) measures the time elapsed since the generation of the freshest update received by the user~\cite{kaul2012}. The AoI increases until the user receives a fresher update. Upon delivery, it is reset to the time elapsed since that update was generated.

Thus the average AoI depends on both how often updates are delivered and how old they are upon delivery. Yates and Kaul~\cite{yates2019} analyze the AoI of multiple sources sharing a queue. Yates et al.~\cite{yates2021} survey the effects of update generation, service times, buffer management, and scheduling on the AoI. Minimizing delay or maximizing throughput need not minimize the AoI. For example, even when the server is idle, it may be suboptimal to generate an update immediately~\cite{sun2017}. If a new update arrives during transmission, should the transmitter switch to it or complete the current update? This preemption problem is studied under a link-capacity constraint in~\cite{wang2019}. For packets of nonuniform sizes over noisy channels, the authors of~\cite{zhou2020} formulate an average-cost Markov decision process and derive structural properties of joint sampling and scheduling policies.

When multiple users share a wireless channel, the transmitter also needs to decide which user to serve in each slot. For periodic arrivals over unreliable broadcast links, Kadota et al.~\cite{kadota2018} show that a greedy policy is optimal in symmetric networks and provide performance guarantees for general networks. With random arrivals, the scheduling problem at a bufferless transmitter is studied in~\cite{hsu2020}, and a Whittle-index formulation is developed in~\cite{hsu2018}. The impact of queueing disciplines under stochastic arrivals is investigated in~\cite{kadota2021}. Coding provides another means of updating multiple users. Chen and Saeedi Bidokhti~\cite{chen2019} study coding over broadcast packet erasure channels with feedback, and Feng and Yang~\cite{feng2019} consider adaptive coding of multi-symbol updates over a two-user broadcast erasure channel. Karevvanavar et al.~\cite{karevvanavar2024} investigate version age over fading broadcast channels. For multiple-input multiple-output (MIMO) uplinks, Chen et al.~\cite{chen2020} study user scheduling, and Liu et al.~\cite{liu2025} consider partially observed arrivals. Wang et al.~\cite{wang2025} develop a low-complexity scheduling policy for single-input multiple-output uplinks.

In a MIMO broadcast channel, the transmitter can serve multiple users simultaneously. How it divides the spatial dimensions among the users determines how soon each user can decode its update. Feng and Yang~\cite{feng2022} consider a system with $K$ source--user pairs, $M$ transmit antennas, $N$ receive antennas at each user, and $B$ symbols per update. For single-antenna users, they consider synchronized updating when $K\le M$ and round-robin synchronized updating when $K>M$. Theorem~2 of~\cite{feng2022} characterizes the minimum summed average AoI for two users except when $N<B$ and $N<M<2N$. For this case, Theorem~3 of~\cite{feng2022} gives a lower bound and a policy with a factor-two guarantee. The analysis in~\cite{feng2022} relies on a separate construction and converse for each regime.

To see the difficulty in the remaining case, suppose that the transmitter serves one user at the maximum rate. It can use the remaining dimensions to start an update for the other user. This may allow the second user to decode earlier, but the update ages while it awaits further service. By deferring transmission, the transmitter can start with a fresher update. How should it allocate the available dimensions when several users have partially transmitted updates?

In this paper, we extend the noiseless finite-field MIMO broadcast model of~\cite{feng2022} to an arbitrary field shared by all users. We assume that each source generates a new update in every slot and that the current channel state information (CSI) is available at the transmitter and all users. Under a full-rank condition on each subset of users, our objective is to minimize the summed long-run average AoI over all payload-independent causal linear precoding policies for any positive integer tuple $(K,M,N,B)$.

For one-slot updates over orthogonal channels, the minimum average age can be characterized in terms of a minimum-mean cycle~\cite{jhunjhunwala2018,jhunjhunwala2020}, and it suffices to search a finite graph~\cite{jhunjhunwala2018}. For bufferless networks with random arrivals, Hsu et al.~\cite{hsu2017} show that the optimal average cost of the age-truncated model converges to that of the unbounded model as the age cap increases.

With multi-slot updates, even if every user's AoI returns to its initial value, repeating the same symbol allocations may fail to reproduce the deliveries. A user may need only one more symbol to decode an update at the beginning of the sequence and have no unfinished update at the end. Even if the remaining sizes agree, the unfinished updates may differ in age. We show how to reproduce the entire state and determine a finite age cap for which a minimum-cycle-mean algorithm~\cite{min_cycle_mean} gives the exact optimum.

Our main contributions are summarized as follows.

First, we characterize the minimum summed average AoI for a general $(K,M,N,B)$ system, including the two-user case with $N<B$ and $N<M<2N$. A linear precoder may combine symbols across users and generation times. Extending the raw-symbol scheduling argument in Lemma~3 of~\cite{feng2022}, we use a flow formulation~\cite{maxflow_mincut_thm} to show that integral symbol scheduling and causal linear precoding can meet exactly the same finite sets of packet deadlines. We then show that it suffices to retain at most one unfinished update per user at each slot end. By reconstructing the state, we derive an explicit age cap polynomial in the numerical system parameters that preserves the optimum even over policies with unbounded ages. The optimum is rational and is attained by repeating the allocations on a minimizing cycle after a finite initialization. For a fixed number of users, we can compute both the optimum and an attaining schedule in time polynomial in the numerical antenna counts and update size.

Second, we investigate how long a period is needed to approach the optimum. The Eywa framework constructs cyclic schedules for one-slot updates~\cite{li2023eywa,li2025eywa}, and Liyanaarachchi et al.~\cite{liyanaarachchi2026} consider heterogeneous service times and packet drops. Here we select a segment of a finite trace and restore its initial state, including the progress on each unfinished update, at a bounded cost. We show that the normalized finite-horizon optimum approaches the infinite-horizon optimum from below, with a gap bounded by a constant divided by the horizon. For any additive accuracy $0<\varepsilon\le1$, a period polynomial in the numerical system parameters and the inverse accuracy suffices, independently of the number of joint states. Consider a feasible $H$-slot allocation of raw symbols starting with unit ages and empty buffers. If $H$ is sufficiently large and the average cost $v$ satisfies the bound in Section~\ref{sec:recovery}, we can construct a periodic schedule with average cost at most $v+O(1/H)$. The construction takes time polynomial in $H$ and the numerical system parameters. Applying it to a trace of minimum finite-horizon cost gives the desired accuracy.

Finally, for $B>\min\{M,N\}$, we derive a lower bound on the minimum summed average AoI. For periodic schedules in normal form, we express the excess above this bound in terms of packet durations, interdelivery intervals, and unused or discarded service. This gives necessary and sufficient conditions for equality. Counting overlapping windows gives an upper bound on the rate of minimum-duration deliveries and identifies regimes where these deliveries alone cannot sustain full useful throughput. We use a cyclic flow test to construct optimal schedules for a family of systems in which the minimum packet duration can be arbitrarily large. Each scheduled update is delivered in this minimum number of slots. We further show that delivering a later update before an earlier one for another user can strictly reduce the accumulated AoI between the same two states over the same number of slots. For $(K,M,N,B)=(2,9,7,12)$, we construct a periodic schedule with such overtaking and prove its global optimality by a matching potential-based converse. The minimum summed average AoI is $55/8$.

The remainder of this paper is organized as follows. Section~\ref{sec:model} describes the system model. In Section~\ref{sec:reduction}, we reduce linear precoding to symbol scheduling. We characterize the minimum summed average AoI in Section~\ref{sec:main} and bound the period of a near-optimal schedule in Section~\ref{sec:recovery}. In Section~\ref{sec:structure}, we derive structural bounds and construct optimal schedules.

\noindent{\bf Notation.} For integers $M,N$, let $[M:N]$ denote the set of integers $\{M,\ldots,N\}$, and let $[M]$ denote $[1:M]$. The packet symbols, channel coefficients, and precoding coefficients belong to a common field $\Fb$. Examples include a finite field $\Fb_q$, the real field $\mathbb R$, and the complex field $\mathbb C$. All ranks are over $\Fb$.

An integer interval is empty if its lower endpoint exceeds its upper endpoint. We write $\mathbf1\{\cdot\}$ for the indicator function and $\operatorname{col}$ for vertical concatenation. Unless otherwise stated, polynomial complexity refers to the numerical values of the parameters.

\section{System Model}\label{sec:model}
Consider a $(K,M,N,B)$-system consisting of $K$ source--user pairs, a transmitter equipped with $M$ antennas, and $N$ receive antennas at each user. Each status update consists of $B$ symbols, where $K,M,N,B$ are positive integers. Time is slotted and indexed by $t\geq 1$. At the beginning of each slot $t\geq 1$, source $k\in [K]$ generates a $B$-symbol update packet $\bm{W}_{k,t}\in \Fb^B$, which is immediately available at the transmitter.

\subsection{Noiseless Channel and Initial Information}\label{sec:model-channel}
In slot $t$, the transmitter sends $\bm{X}(t)\in\Fb^M$ and user $k$ observes
\begin{align}
&\bm{Y}_k(t)=\bm{H}_k(t)\bm{X}(t), \quad \bm{H}_k(t)\in\Fb^{N\times M} ,\notag
\end{align}
where $\bm{H}_k(t)$ is the channel matrix from the transmitter to user $k$. For each nonempty $\mathcal S\subseteq[K]$, let $\bm H_{\mathcal S}(t)$ be the matrix obtained by stacking the channel matrices of the users in $\mathcal S$ in increasing order of user index. Write $\bm H(t)=\bm H_{[K]}(t)$. We assume that, almost surely,
\begin{align}
&\operatorname{rank}\bm H_{\mathcal S}(t)=\min\{M,N|\mathcal S|\}
\quad \text{for all }\varnothing\ne\mathcal S\subseteq[K]\text{ and }t\geq1.\label{eq:subset-rank}
\end{align}
Let $\bm{H}^t=(\bm{H}(1),\ldots,\bm{H}(t))$ denote the CSI available up to and including slot $t$. We assume that the transmitter and all users know $\bm{H}(t)$ at the beginning of the slot and that the channel process is independent of the packet values. The symbols generated after time zero can take any values in their joint Cartesian product alphabet. When the field is $\mathbb R$ or $\mathbb C$, we assume exact arithmetic and noiseless observations, with no constraint on the transmit power.

The per-user and total spatial degrees of freedom (DoF) are
\begin{align}
&C_{\mathrm{u}}:=\min\{M,N\},\qquad C_{\mathrm{tot}}:=\min\{M,KN\}, \notag
\end{align}
which bound the numbers of independent linear observations per slot at one user and at all users jointly, respectively.

Each user's initial delivered timestamp is 0 or earlier. Initial side information concerns only packets generated at or before slot 0. Even after the initial symbols and side information are fixed, the packets generated from slot 1 onward remain unrestricted. {Let $\bm{W}_{\mathrm{init}}$ be the vector of initial symbols available for transmission, taken to be $\mathbf{0}$ if there are no such symbols.}

\begin{remark}[Channel rank assumption]
In~\cite{feng2022}, every square submatrix of the channel matrix is assumed to be nonsingular almost surely. This implies~\eqref{eq:subset-rank}. To see why the converse need not hold, consider two users whose channel matrices are both $\bm I_2$. Each channel matrix has rank two, and so does the stacked matrix, although its first and third rows are identical. Both assumptions hold almost surely when the real or complex channel coefficients have a joint density in each slot.
\end{remark}

\subsection{Admissible Policies and Linear Encoding}\label{sec:model-encoding}
An admissible policy is a collection
\begin{align}
&\pi=(P_{\mathrm{R}},\{\mu_t\}_{t\geq 1},\{\psi_{k,\ell,t}\}_{t\geq 1,k\in[K],\ell\in[t]}),\notag
\end{align}
where $P_{\mathrm{R}}$ is a randomization law, $\mu_t$ is a causal precoding rule, and $\psi_{k,\ell,t}$ is a decoding rule for packet $\bm{W}_{k,\ell}$ at the end of slot $t$. The random seed $\mathrm{R}$ specifies all random choices made by the policy and is jointly independent of the channel process and the packet values. A deterministic policy uses a constant seed. Let $\Pi$ denote the class of admissible policies satisfying the encoding and exact-decoding requirements below.

For a fixed initial configuration, the rule $\mu_t$ selects the precoding matrices according to
\begin{align}
&(\bm{V}_0(t),\{\bm{V}_{k,\ell}(t)\}_{k\in[K],\ell\in[t]})=\mu_t(\bm{H}^t,\mathrm{R}), \label{eqn:model-precoding}
\end{align}
where we suppress the dependence on payload-independent initial information, such as the initial delivered timestamps. The causal linear encoder transmits
\begin{align}
&\bm{X}(t)=\sum_{k=1}^K\sum_{\ell=1}^t \bm{V}_{k,\ell}(t)\bm{W}_{k,\ell}+\bm{X}_0(t),\quad \bm{V}_{k,\ell}(t)\in\Fb^{M\times B},  \ \bm{X}_0(t)\in\Fb^M,  \label{eqn:encoder}\\*
&\bm{X}_0(t)=\bm{V}_0(t)\bm{W}_{\mathrm{init}}, \notag
\end{align}
where $\bm{V}_{k,\ell}(t)$ is the \emph{precoding matrix} applied to packet $\bm{W}_{k,\ell}$ in slot $t$, and $\bm{X}_0(t)$ is the contribution of the initial symbols $\bm{W}_{\mathrm{init}}$. Setting a precoding matrix to $\mathbf{0}$ excludes the corresponding packet from that transmission. By the end of each slot, all users know the precoding matrices for that slot. Each user may decode using its own observations through the current slot, the available CSI and precoding matrices, and its initial side information.

\begin{remark}[Precoding dependence]
In (\ref{eqn:model-precoding}), the transmitter may use the current and past CSI, earlier precoding matrices, and other payload-independent information computed recursively from the same history and seed. It cannot use future CSI or packet values. The rule may depend on the packet generation times and need not be stationary or periodic. Given the channel history and the random seed $\mathrm{R}$, the precoding matrices in (\ref{eqn:encoder}) are fixed, so the transmitted vector is linear in the packet symbols. Allowing $\bm{V}=\bm{V}(\bm{W})$ could make this map nonlinear.
\end{remark}

\subsection{Exact Decoding}\label{sec:model-decoding}
Decoding a packet requires unique recovery of all $B$ symbols. Fix the channel history and precoding matrices. A \emph{candidate assignment} $\bm{\omega}$ specifies possible values for all packet symbols generated through slot $t$, including unknown initial symbols. Its component $\bm{\omega}_{k,\ell}\in \Fb^B$ is a candidate value of packet $\bm{W}_{k,\ell}$.

Let $\mathcal{C}_k(t)$ be the set of all assignments consistent with the initial side information of user $k$ and its observations $\bm{Y}_k(1),\ldots,\bm{Y}_k(t)$ under the fixed channel and precoding matrices. Packet $\bm{W}_{k,\ell}$ is exactly recoverable at the end of slot $t$ if
\begin{align}
&|\{\bm{\omega}_{k,\ell}:\bm{\omega}\in\Cc_k(t)\}|=1, \label{eqn:model-decoding-1}
\end{align}
where $\{\bm{\omega}_{k,\ell}:\bm{\omega}\in\Cc_k(t)\}$ denotes the set of possible values of $\bm{W}_{k,\ell}$. In other words, two assignments consistent with the same observations and side information may differ on other packets, but they must agree on the packet to be decoded. Since the actual assignment is consistent with the noiseless observations, the unique value $\bm{\omega}_{k,\ell}$ must equal $\bm{W}_{k,\ell}$ whenever (\ref{eqn:model-decoding-1}) holds.

Under the zero-error requirement, the decoding rule $\psi_{k,\ell,t}$ returns the unique packet value when (\ref{eqn:model-decoding-1}) holds and an erasure symbol otherwise. Recovering only part of a packet does not count as decoding it.

{For the converse, we reveal all initial symbols to the users. Appendix~\ref{app:decoding} gives the corresponding rank criterion for exact recovery.}

\subsection{Age of Information and Objective}
Let $G_k(t)$ denote the generation time of the freshest update decoded by user $k$ by the end of slot $t$, where $G_k(0)\leq 0$ is the initial delivered timestamp. We define the AoI of the user at the end of the slot as
\begin{align}
&\delta_k(t):=t-G_k(t)+1. \notag
\end{align}
Thus, if a user decodes an update in the slot in which it is generated, its AoI is reset to 1. For simultaneous deliveries, only the freshest timestamp matters. We assume that all initial ages $\{\delta_k(0)\}_{k}$ are finite.

Our objective is to minimize the summed long-run average AoI at the users, i.e.,
\begin{align}
&\Delta(\pi):=\sum_{k=1}^K\limsup_{T\rightarrow\infty}\frac{1}{T}\Eb_\pi\left[\sum_{t=1}^T\delta_k(t)\right], \qquad \Delta^*=\inf_\pi \Delta(\pi), \notag
\end{align}
{where $\Eb_\pi$ averages over the channel process and the policy's random seed. We take the upper limit separately for each user before summing over users. The infimum is over all admissible policies $\pi\in\Pi$.}

\section{From Linear Coding to Symbol Scheduling}\label{sec:reduction}
A linear combination of symbols from several packets need not specify how much service each packet receives. We show that whenever a causal linear policy can meet a set of decoding deadlines, so can an integral allocation of raw symbols. We then use the decoding times of packets that reduce the AoI as deadlines and derive the state representation in Section~\ref{sec:main}.

\subsection{Packet-Window Theorem}\label{sec:pac-win-thm}
Fix $n$ distinct packets $\bm{W}_{j}=\bm{W}_{k_j,g_j}$. Packet $j$ is intended for user $k_j$, is generated in slot $g_j\geq 1$, and must be decoded by the end of slot $d_j\geq g_j$. Let $I_j=[g_j:d_j]$ and $T=\max_j d_j$. For $J\subseteq [n]$, the set of users with at least one selected packet whose window contains slot $t$ is
\begin{align}
&\Uc_J(t):=\{k_j:j\in J, \ t\in I_j\}.\notag
\end{align}
A user is counted only once in slot $t$, even if several of its packet windows cover the slot. Membership in $\Uc_J(t)$ depends only on the windows and does not imply service in that slot.

\begin{theorem}[Packet-window theorem]\label{thm:pac-window}
Under the model of Section~\ref{sec:model}, an admissible causal linear policy can deliver all $n$ packets by their deadlines for every packet assignment and every channel sequence satisfying~\eqref{eq:subset-rank} if and only if
\begin{align}
&B|J|\leq \sum_{t=1}^{T}\min\{M,N|\Uc_J(t)|\}=\sum_{t=1}^{T}\min\{C_{\mathrm{tot}},C_{\mathrm{u}}|\Uc_J(t)|\}, \quad \mbox{for every $J\subseteq [n]$.}\label{eqn:pac-window-1}
\end{align}
Whenever these inequalities hold, {there exist nonnegative integers} $f_{j,t}$ satisfying
\begin{align}
&f_{j,t}=0 \ (t\notin I_j),\qquad \sum_{t\in I_j}f_{j,t}=B,\qquad \sum_{j:k_j=k}f_{j,t}\leq C_{\mathrm{u}},\qquad \sum_{j=1}^n f_{j,t}\leq C_{\mathrm{tot}}. \label{eqn:pac-window-2}
\end{align}
Sending $f_{j,t}$ previously unsent symbols of packet $j$ in slot $t$ meets every deadline and can be implemented using only current CSI.
\end{theorem}
\begin{proof}
\emph{Necessity.} {The case $J=\varnothing$ is immediate. Fix a nonempty subset} $J\subseteq[n]$. We prove the inequality for any fixed channel history and policy seed under which all deadlines are met for every packet assignment. The precoding matrices remain fixed as the packet values vary. Give a joint decoder all packets generated through slot $T$ that lie outside $J$, all initial symbols and initial decoder information, and the observations
\begin{align}
&\bm{Z}_J(t):=\operatorname{col}_{k\in\Uc_J(t)}\bm{Y}_k(t), \quad 1\leq t\leq T. \label{eqn:pac-window-3}
\end{align}
The observation vector is empty when $\Uc_J(t)=\varnothing$.

Relabel the packets in $J$ so that $g_1\leq \ldots\leq g_{|J|}$, breaking ties arbitrarily. We show by induction that the joint decoder can recover $ \bm{W}_1,\ldots,\bm{W}_{|J|}$. Suppose it has recovered the packets preceding $\bm{W}_j$. For $t<g_j$, every packet in (\ref{eqn:encoder}) is either given to the decoder or already recovered. The decoder can therefore reconstruct $\bm{X}(t)$ and hence the observations of user $k_j$ before slot $g_j$. For $g_j\leq t\leq d_j$, user $k_j$ belongs to $\Uc_J(t)$, so (\ref{eqn:pac-window-3}) supplies its observations directly. The joint decoder can now apply the user's decoding rule to recover $\bm{W}_j$. The argument covers ties since packets generated in the same slot cannot appear in earlier transmissions.

Subtract the known contributions and stack the remaining observations as $\bm{A}_J\bm{W}_J$, where $\bm{W}_J$ has $B|J|$ coordinates. Since the decoder recovers every possible value of $\bm{W}_J$, the map $\bm{A}_J$ is injective. Otherwise, two assignments differing by a nonzero kernel vector would give identical observations and side information. The block for slot $t$ factors as
\begin{align}
&\bm{A}_J(t)=\bm{H}_{\Uc_J(t)}(t)\bm{V}_J(t), \notag
\end{align}
{where $\bm{W}_J$ stacks the selected packets, $\bm{H}_{\Uc_J(t)}(t)$ stacks the channel matrices of the users in $\Uc_J(t)$, and $\bm{V}_J(t)$ concatenates the corresponding precoding matrices in the order of $\bm W_J$, with a zero block for each packet generated after slot $t$. The channel matrix has $N|\Uc_J(t)|$ rows and $M$ columns.} It follows that
\begin{align}
&B|J|=\operatorname{rank} \bm{A}_J\leq \sum_{t=1}^{T}\operatorname{rank}\bm{A}_J(t)\leq \sum_{t=1}^T\min\{M,N|\Uc_J(t)|\}. \notag
\end{align}
The two expressions in (\ref{eqn:pac-window-1}) agree by $|\Uc_J(t)|\leq K$ and the definitions of $C_{\mathrm{u}}$ and $C_{\mathrm{tot}}$.

\emph{Sufficiency.} To impose the per-user and aggregate constraints separately, we construct a flow network with source $s_0$, packet nodes $P_j$, user-slot nodes $R_{k,t}$, slot nodes $S_t$, and sink $z_0$. Table~\ref{tab:pac-window} gives the arc capacities.
\begin{table}[ht]
    \centering
    \begin{tabular}{@{}l l l@{}}
    \toprule
        Arc & Condition & Capacity \\ \midrule
        $s_0\rightarrow P_j$ & $j\in[n]$ & $B$ \\
        $P_j\rightarrow R_{k_j,t}$ & $t\in I_j$ & $nB+1$ \\
        $R_{k,t}\rightarrow S_t$ & $k\in[K]$, $t\in[T]$ & $C_{\mathrm{u}}$ \\
        $S_t\rightarrow z_0$ & $t\in[T]$ & $C_{\mathrm{tot}}$ \\
        \bottomrule
    \end{tabular}
    \caption{Arcs and capacities of the flow network for the packet-window theorem.}
    \label{tab:pac-window}
\end{table}
The cut separating the source $s_0$ from all other nodes has capacity $nB$. Thus no minimum cut crosses an arc of capacity $nB+1$. Let $J$ index the packet nodes on the source side of a minimum cut. Every user-slot node $R_{k,t}$ with $k\in\Uc_J(t)$ must also lie on the source side. Among cuts with this packet set $J$ that cross no arc from a packet node to a user-slot node, the minimum capacity is
\begin{align}
&B(n-|J|)+\sum_{t=1}^T\min\{C_{\mathrm{tot}},C_{\mathrm{u}}|\Uc_J(t)|\}. \notag
\end{align}
Indeed, $S_t$ costs $C_{\mathrm{tot}}$ on the source side and at least $C_{\mathrm{u}}|\Uc_J(t)|$ on the sink side. Place all unforced user-slot nodes on the sink side and choose the cheaper side for each $S_t$. By (\ref{eqn:pac-window-1}), every cut has capacity at least $nB$. To construct an integral flow~\cite{maxflow_mincut_thm}, start with zero flow. Find a path from $s_0$ to $z_0$ along which each forward arc has unused capacity and each backward arc carries positive flow. Add one unit on each forward arc and subtract one on each backward arc. Repeat until no such path remains. The nodes reachable from $s_0$ by these steps form the source side of a cut. Every arc leaving this set is saturated and every arc entering it carries zero flow. Thus the flow value equals the cut capacity and must be $nB$. The flows on $P_j\to R_{k_j,t}$ specify the symbol allocations in (\ref{eqn:pac-window-2}).

To implement the allocation in a slot, let $u_k(t)=\sum_{j:k_j=k}f_{j,t}$ and $L=\sum_{k=1}^{K} u_k(t)$. If $L=0$, transmit zero. Otherwise, for each nonempty $\mathcal S\subseteq[K]$, the flow constraints give $\sum_{k\in\mathcal S}u_k(t)\leq\min\{M,N|\mathcal S|\}=\operatorname{rank}\bm H_{\mathcal S}(t)$ by~\eqref{eq:subset-rank}. By Lemma~\ref{lem:row-selection}, we can select $u_k(t)$ receive rows at each user $k$ such that all $L$ selected rows are linearly independent. The matrix obtained by stacking these rows has rank $L$. Hence it contains $L$ columns forming a nonsingular submatrix $\tilde{\bm H}(t)$. Choose the first admissible row and column selections in a fixed index order. Let $\bm{z}(t)$ list the allocated raw symbols in the order of the selected receive rows. On the selected transmit coordinates, send
\begin{align}
&\bm{X}_{\mathrm{selected}}(t)=\tilde{\bm{H}}(t)^{-1}\bm{z}(t), \label{eqn:pac-window-7}
\end{align}
and set the other transmit coordinates to zero. Each user observes its assigned symbols directly on the selected receive coordinates. Fix a feasible allocation and a symbol order for each packet in advance. Implementing (\ref{eqn:pac-window-7}) then requires only current CSI and packets already generated. Thus the policy is causal and meets all deadlines.
\end{proof}

Theorem~\ref{thm:pac-window} applies to prescribed deadlines. To compare two policies in terms of the AoI, it suffices to meet the deadlines of those packets whose delivery advances a user's freshest decoded timestamp.

\subsection{Finite-Horizon AoI Dominance}\label{sec:finite-age-dominance}
A \emph{raw-symbol trace} is a finite allocation of previously unsent packet symbols satisfying the per-user and total constraints in (\ref{eqn:pac-window-2}). A symbol of $\bm W_{k,g}$ can be allocated only in a slot $t\ge g$. A trace may end with unfinished packets. The packet is delivered once all $B$ symbols have been allocated. For the converse, keep the encoder fixed, grant each user an update with timestamp zero, and reveal all initial symbols. This \emph{normalized initialization} has $G_k(0)=0$ and $\delta_k(0)=1$. {A superscript on $\delta_k(t)$ identifies the trace or policy that generates the age trajectory. In $\delta_k^\pi(t;\xi)$, we also specify the realization $\xi$ of the channel and policy randomness.} For fixed encoding rules, this additional information can only reduce or leave unchanged each user's age. Thus, a lower bound under normalized initialization also applies to the original system.

\begin{corollary}[Finite-horizon AoI dominance]\label{coro:dominance}
Fix an admissible policy $\pi$, a horizon $T$, and a realization $\xi$ of the channel and policy randomness through $T$. In the normalized system there exists a feasible raw-symbol trace $\sigma=\sigma(\pi,T,\xi)$ such that
\begin{align}
&\delta_k^\sigma(t)\leq \delta_k^\pi(t;\xi), \quad k\in[K], \ t\in[T]. \label{eqn:domin-1}
\end{align}
\end{corollary}
\begin{proof}
Fix the original encoder, the channel history, and the random seed. In the normalized system, retain the packets generated after time zero that advance a user's freshest decoded timestamp by slot $T$. For simultaneous deliveries to a user, keep only the freshest packet. After subtracting the contributions of the revealed initial symbols, the observations are linear in the remaining unrestricted symbols. Recoverability is thus independent of their values, as shown in Appendix~\ref{app:decoding}. Set each retained packet's deadline to its first decoding time under this normalization. On this fixed history, the necessity argument in Theorem~\ref{thm:pac-window} gives~\eqref{eqn:pac-window-1} for the retained packets. The integral flow gives a raw-symbol trace meeting all deadlines. If no packet is retained, use the idle trace. Whenever the normalized decoder advances to a retained timestamp, the trace has delivered that packet or a fresher one. The trace starts with timestamp zero, so its ages are no larger than those under the normalized decoder, which in turn are no larger than those under $\pi$. This proves \eqref{eqn:domin-1}.
\end{proof}

\begin{remark}[Causality of the comparison]
Since the trace can depend on the entire history through $T$, Corollary~\ref{coro:dominance} need not yield a single causal policy that dominates $\pi$ for all horizons. To see why a \emph{uniform finite-horizon converse} suffices, suppose that every feasible raw-symbol trace satisfies
\begin{align}
&\sum_{t=1}^T\sum_{k=1}^K\delta_k^\sigma(t)\geq \lambda T-C. \notag
\end{align}
Here $C$ is independent of both the trace and $T$. By (\ref{eqn:domin-1}), the same bound holds for each realization of the original policy. We can now take expectations to obtain
\begin{align}
&\Delta(\pi)=\sum_{k=1}^{K}\limsup_{T\rightarrow\infty}\frac{1}{T}\Eb_\pi\left[\sum_{t=1}^{T}\delta_k(t)\right]
\geq \limsup_{T\rightarrow\infty}\frac{1}{T}\Eb_\pi\left[\sum_{t=1}^{T}\sum_{k=1}^{K}\delta_k(t)\right] \geq \lambda.  \label{eqn:domin-3}
\end{align}
The first inequality follows since the upper limit of a finite sum is at most the sum of the corresponding upper limits. We establish achievability separately by constructing a causal policy in Section~\ref{sec:achievability}.
\end{remark}

\subsection{An AoI-Dominating Normal Form}\label{sec:normal-form}
A raw-symbol trace is in \emph{normal form} if each user has at most one unfinished packet at the end of each slot, this packet is fresher than the user's latest delivery, and every retained packet is generated in its first service slot. The transmitter may pause a packet and resume it later, or discard it permanently. We omit any service to a packet discarded unfinished in the same slot. The transmitter may also complete one packet and start another in the same slot.

\begin{proposition}[{AoI-dominating normal form}]\label{prop:normal-form}
Every finite raw-symbol trace from normalized initialization admits a {normal-form trace} whose user ages are no larger in any slot. The transformation does not increase any user's symbol allocation in any slot.
\end{proposition}
\begin{proof}
Fix a user. Whenever its freshest delivered timestamp increases, retain only the packet with that new timestamp. In delivery order, the retained packets have generation times $g_1<\cdots<g_n$ and delivery times $d_1<\cdots<d_n$. Take $d_i$ as the deadline of packet $i$. Retain exactly $B$ service positions for each packet and order the positions chronologically, breaking ties within a slot arbitrarily.

Suppose two adjacent positions in slots $p\leq q$ carry labels $j>i$. Exchange the labels. Packet $i$ is available at $p$ since $p\geq g_j\geq g_i$, and moving its service earlier preserves its deadline $d_i$. Packet $j$ is available at $q$, and its service still meets $d_j$ since $q\leq d_i<d_j$. The exchange leaves the per-slot allocations unchanged and removes one inversion. After finitely many exchanges, the packets receive service sequentially in generation order and all original deadlines are met.

After sorting, let $a_i\geq g_i$ be the first slot in which packet $i$ receives service. Provisionally relabel its service positions with generation time $a_i$. Since $a_1\le\cdots\le a_n$, several labels may coincide. For each such group, keep only the first packet to complete. If distinct labels complete in the same slot, keep only the freshest one. Assign the $B$ distinct symbols of the update generated at each surviving $a_i$ to its service positions. Each such update is available by its first service slot. Each omitted delivery is matched by an equally fresh or fresher one no later than its original deadline.

After sorting and deletion, each user has at most one unfinished packet at any slot end. It is generated in its first service slot and is fresher than the latest delivery. A completion and a fresh start may still occur in the same slot. The resulting trace never decreases the freshest delivered timestamp or increases the service allocated to any user in any slot.
\end{proof}

By Corollary~\ref{coro:dominance} and Proposition~\ref{prop:normal-form}, it suffices to prove the converse for normal-form traces. The ordering argument applies separately to each user and imposes no delivery order across users. We use this normal form to define the state of each user in Section~\ref{sec:main}.

\section{Finite-State Characterization of the Minimum AoI}\label{sec:main}
Two users with the same AoI may need different numbers of symbols to decode their updates. Even if both can decode in the next slot, their age reductions depend on when the updates were generated. We thus record both the remaining size and the age of each unfinished packet. Reconstructing these states enables us to obtain short periodic schedules in Section~\ref{sec:recovery} and to analyze optimal cycles in Section~\ref{sec:structure}.

\subsection{State Representation and Feasible Actions}\label{sec:s-a-rep}
Let $z_k=(\delta_k,\tau_k,w_k)$ denote the state of user $k$ at the end of a slot, where $\delta_k$ is its AoI. If the user has an unfinished packet, $\tau_k$ is the age of this packet and $w_k$ is the number of symbols still needed to decode it. Otherwise, we set $(\tau_k,w_k)=(0,0)$. Specifically, if the packet was generated in slot $g$ and is still pending at the end of slot $t$, then $\tau_k=t-g+1$.

Define the minimum packet duration $T_{\mathrm{u}}$ and the pointwise lower bound $S_{\mathrm{lb}}$ on the summed age by
\begin{align}
&T_{\mathrm{u}}:=\left\lceil\frac{B}{C_{\mathrm{u}}}\right\rceil,\qquad S_{\mathrm{lb}}:=KT_{\mathrm{u}}+\mathbf{1}_{\{KB>T_{\mathrm{u}}C_{\mathrm{tot}}\}}. \label{eqn:s-a-rep-1}
\end{align}
For every normalized raw-symbol trace and every $t\geq T_{\mathrm{u}}$, we have
\begin{align}
&\delta_k(t)\geq T_{\mathrm{u}} \ (k\in[K]),\qquad \sum_{k=1}^K\delta_k(t)\geq S_{\mathrm{lb}}. \label{eqn:s-a-rep-2}
\end{align}
A packet generated after time zero requires at least $T_{\mathrm{u}}$ service slots, and the initial update with timestamp zero has age $t+1$. If all $K$ users have age $T_{\mathrm{u}}$, each must have received its packet generated in slot $t-T_{\mathrm{u}}+1\geq 1$. All these packets must therefore have been delivered in the same $T_{\mathrm{u}}$-slot window, which requires $KB\leq T_{\mathrm{u}}C_{\mathrm{tot}}$. The condition $t\geq T_{\mathrm{u}}$ excludes the initial transient.

For an integer $A\geq T_{\mathrm{u}}$, define the local state space by
\begin{align}
&\Sc_A:=\left\{(\delta,0,0):\delta\in[T_{\mathrm{u}}:A]\right\} \nonumber\\*
&\quad\cup \left\{(\delta,\tau,w):\delta\in[T_{\mathrm{u}}:A], \ \tau\in[1:\delta-1],\ w\in[\max\{1,B-\tau C_{\mathrm{u}}\}:B-1]\right\}. \notag
\end{align}
Define the set of joint states by
\begin{align}
&\Vc_A:=\left\{\left((\delta_k,\tau_k,w_k)\right)_{k=1}^K\in\Sc_A^K:\sum_{k=1}^K\delta_k\geq S_{\mathrm{lb}}\right\}. \notag
\end{align}
An unfinished packet must be fresher than the latest delivery, i.e., $\tau<\delta$. Since it has received $B-w$ symbols over $\tau$ slots, we also have $B-w\leq \tau C_{\mathrm{u}}$. We need not check whether each vertex is reachable, since every cycle is executable after initialization by Lemma~\ref{lemma:cycle}.

Within each packet we transmit the symbols in a fixed order, so the remaining size $w$ determines which symbols are still needed. Table~\ref{tab:action_space} lists the local transitions. A joint action selects one row for each user and assigns nonnegative integer service amounts satisfying
\begin{align}
&0\leq u_k\leq C_{\mathrm{u}},\qquad \sum_{k=1}^{K}u_k\leq C_{\mathrm{tot}}. \notag
\end{align}
\begin{table}[ht]
    \centering
    \begin{tabular}{@{}l l l@{}}
    \toprule
        Action & Service condition & Next local state \\ \midrule
        Discard and idle & $u=0$ & $(\delta+1,0,0)$ \\
        Discard and start a fresh packet & $1\leq u< B$ & $(\delta+1,1,B-u)$ \\
        Deliver a fresh packet & $u=B$ & $(1,0,0)$ \\
        Continue or pause service & $0\leq u< w$ & $(\delta+1,\tau+1,w-u)$ \\
        Finish the pending packet & $u=w$ & $(\tau+1,0,0)$ \\
        Finish one packet and start another & $u=w+v$, $1\leq v< B$ & $(\tau+1,1,B-v)$ \\
        \bottomrule
    \end{tabular}
    \caption{Local transitions from $(\delta,\tau,w)$. All variables are integers. Each row requires $u\leq C_{\mathrm{u}}$, and the last three also require $w>0$.}
    \label{tab:action_space}
\end{table}

We retain a transition only if its target belongs to $\Vc_A$. We assign to each retained edge $e:v\to v'$ the cost
\begin{align}
&\mathrm{c}(e):=\sum_{k=1}^{K}\delta'_k, \notag
\end{align}
the sum of the user ages at the end of the slot. {Here $\delta'_k$ is user $k$'s age in the target state $v'$. This defines the finite directed graph} $\Gc_A(\Vc_A,\Ec_A)$. Edges with the same endpoints have the same cost, so we can merge them and retain one allocation. {If $\Gc_A$ contains a directed cycle, let $\lambda_A$ denote its minimum cycle mean.}

A paused packet ages while its remaining size stays the same. Discarding it forfeits all previous service. A fresh packet can be delivered immediately only if $B\leq C_{\mathrm{u}}$. If the pending and fresh packets both finish in the same slot, discarding the pending packet instead gives the same next state with less service. The fresh-delivery row therefore suffices.

\subsection{Minimum Summed Average AoI}\label{sec:characterization}
We now specify a finite age cap for which the minimum cycle mean equals the optimum over all admissible policies.

\begin{theorem}[Exact finite-state characterization]\label{thm:main}
Let $A_{\mathrm{cap}}=A_{\mathrm{cap}}(K,M,N,B)$ be the explicit integer in Appendix~\ref{app:age-cap}. The graph $\Gc_{A_{\mathrm{cap}}}$ contains a directed cycle and
\begin{align}
&\Delta^*(K,M,N,B)=\lambda_{A_{\mathrm{cap}}}=\min_{\Gamma\in\Ccc_{A_{\mathrm{cap}}}}\frac{\sum_{e\in\Gamma}\mathrm{c}(e)}{|\Gamma|}, \label{eqn:main-1}
\end{align}
where $\Ccc_{A_{\mathrm{cap}}}$ is the set of simple directed cycles in $\Gc_{A_{\mathrm{cap}}}$. An optimal deterministic symbol-allocation schedule is periodic after at most $A_{\mathrm{cap}}$ startup slots. It uses only current CSI for precoding, and every user's age is at most $A_{\mathrm{cap}}$ thereafter. If $V=|\Vc_{A_{\mathrm{cap}}}|$, an optimal period and the reduced denominator of $\Delta^*$ are at most $V$.

Moreover, an explicit finite boundary correction $E_{\mathrm{bd}}={E_{\mathrm{bd}}(K,M,N,B)}$, given in Appendix~\ref{app:age-cap}, satisfies
\begin{align}
&\sum_{t=1}^{T}\sum_{k=1}^{K}\delta_k^\pi(t)\geq \lambda_{A_{\mathrm{cap}}} T-E_{\mathrm{bd}} \label{eqn:main-2}
\end{align}
for every admissible policy $\pi$, every horizon $T$, and every channel and policy-randomness realization satisfying the model assumptions. The bound applies to the permitted original initial conditions and requires no bounded-age, periodicity, or recurrence assumption on $\pi$.
\end{theorem}
After initialization, only the packet choices and symbol allocations need to repeat. The precoder can still adapt to the current CSI. In Section~\ref{sec:achievability}, we prove $\Delta^*\leq \lambda_{A_{\mathrm{cap}}}$ by implementing a minimizing cycle. Section~\ref{sec:converse} establishes (\ref{eqn:main-2}) even for policies that leave the capped graph.

\subsection{{Polynomial Age Cap}}\label{sec:polynomial-cap}
To bound both age coordinates in Theorem~\ref{thm:main}, we compare the cost of letting a user age with that of returning to a prescribed state.

The schedules in Section~\ref{sec:core} identify a set of core states with small summed age. The threshold $A_{\mathrm{core}}$ bounds each user's age in a core state and the number of slots needed to reproduce it. If a user's age rises sufficiently between consecutive visits to the core, we can replay the second state. Since replay can change the duration, we compare costs after subtracting the minimum cycle mean per slot. Appendix~\ref{app:age-cap} specifies the required rise $R_{\mathrm{exc}}$ and sets $A_{\mathrm{cap}}=A_{\mathrm{core}}+R_{\mathrm{exc}}-1$. Thus we can bound the cap before constructing the graph.
\begin{corollary}[Polynomial age cap]\label{cor:polynomial-cap}
With $T_{\mathrm{u}}$ from \eqref{eqn:s-a-rep-1}, the cap in Appendix~\ref{app:age-cap} satisfies
\begin{align}
&A_{\mathrm{cap}}\le(1+\sqrt K)
\left\lceil\frac{(K^2+2)T_{\mathrm{u}}-K}{2}\right\rceil
=O(K^{5/2}T_{\mathrm{u}}).\notag
\end{align}
\end{corollary}

\begin{proof}
The serial schedule in Section~\ref{sec:core} gives an upper bound on $A_{\mathrm{core}}$. The bound on the required rise is $R_{\mathrm{exc}}\le\lceil\sqrt K\,A_{\mathrm{core}}\rceil$, as shown in Appendix~\ref{app:polynomial-cap}.
\end{proof}

For fixed $K$, the polynomial age bound enables us to compute the optimum in time polynomial in the numerical antenna counts and update size, as we show in Section~\ref{sec:computation}. However, the number of joint states can grow exponentially with $K$. In Section~\ref{sec:recovery}, we bound the period of a near-optimal schedule independently of the number of joint states.

\subsection{Achievability}\label{sec:achievability}
{For $A=A_{\mathrm{cap}}$, we prove cycle existence in Section~\ref{sec:core}. Here we show that for any integer $A\geq T_{\mathrm{u}}$, we can implement a cycle in $\Gc_A$ even if its initial state specifies packets that the transmitter has never served.}

\begin{lemma}[Cycle executability]\label{lemma:cycle}
For every integer $A\geq T_{\mathrm{u}}$, each directed cycle of $\Gc_A$ admits a causal implementation whose retained full state agrees with the repeated cycle by the end of slot $A$.
\end{lemma}
\begin{proof}
Starting at an arbitrary phase at time zero, repeat the states and actions of the cycle. Let $G_k(t)=t-\delta_k(t)+1$ be the generation time of user $k$'s latest delivered packet, and let {$P_k(t)=t-\tau_k(t)+1$ be the generation time of its unfinished packet, if any.} By Table~\ref{tab:action_space}, $G_k$ increases upon a delivery and otherwise remains unchanged. Continuing or pausing the same unfinished packet preserves {$P_k(t)$}, whereas starting a fresh packet in slot $t$ sets $P_k(t)=t$.

Discard the initial unfinished packets and omit all service to packets generated at or before time zero. Follow the prescribed allocations to later packets, including a fresh start that shares a slot with an omitted completion. These omissions preserve feasibility and the remaining size of every packet generated after time zero.

At $t=A$, we have $G_k(A)=A-\delta_k(A)+1\geq 1$. Hence each user's {latest delivery on the cycle} corresponds to an actual delivery fresher than all initial information. For any unfinished packet on the cycle, $P_k(A)=A-\tau_k(A)+1\geq 2$ since $\tau_k<\delta_k(A)\leq A$. Thus the implementation started this packet in the prescribed slot and has the same number of symbols $w_k(A)$ left to transmit. All three coordinates agree with the cycle at $t=A$ and thereafter. The selected receive coordinates recover every assigned raw symbol. Before the prescribed completion, at least one packet coordinate has yet to be transmitted, so exact decoding over the full alphabet rules out earlier recovery. The implementation therefore realizes all prescribed deliveries of packets generated after time zero.
\end{proof}

For any cycle $\Gamma$, the finite startup interval makes no contribution to any user's limiting time average. The resulting policy attains the summed average AoI
\begin{align}
&\overline{\mathrm{c}}(\Gamma):=\frac{1}{|\Gamma|}\sum_{e\in\Gamma}\mathrm{c}(e),\qquad \Delta^*\leq \overline{\mathrm{c}}(\Gamma), \notag
\end{align}
and every user's age is at most $A$ after startup. Hence, whenever $\Gc_A$ contains a cycle, its minimum cycle mean is achievable.

Since a simple cycle contains at most $|\Vc_A|$ edges and each edge cost is an integer, its period and the reduced denominator of its mean are both bounded by $|\Vc_A|$. Only the allocations and packet choices need to repeat. As in Theorem~\ref{thm:pac-window}, the transmitter selects the precoder in each slot according to the current CSI.

\subsection{Converse}
\label{sec:converse}
To prove (\ref{eqn:main-2}) and hence $\Delta^*\geq \lambda_{A_{\mathrm{cap}}}$, let $A=A_{\mathrm{cap}}$ and $\lambda_A=\lambda_{A_{\mathrm{cap}}}$. We replace excursions beyond the cap by replaying the state at the end of each excursion. Since replay can change the duration, we compare costs after subtracting the target average for each slot. The reduction in Section~\ref{sec:reduction} extends the bound to every admissible policy. Together with Section~\ref{sec:achievability}, this proves Theorem~\ref{thm:main}.

\conversesubsection{Baselines and the Bounded Core}\label{sec:core}
The shortest window for serving one packet per user has length $T_{\mathrm{batch}}=\max\{T_{\mathrm{u}},\lceil KB/C_{\mathrm{tot}}\rceil\}$. Define the baseline bounds
\begin{align}
&\overline{\Delta}_{\mathrm{ser}}:=\frac{K}{2}[(K+2)T_{\mathrm{u}}-1],\qquad \overline{\Delta}_{\mathrm{batch}}:=\frac{K}{2}[3T_{\mathrm{batch}}-1], \notag
\end{align}
which give upper bounds on the summed average AoI of the serial and batch schedules, respectively.

\begin{lemma}[Two feasible baselines]\label{lemma:baseline}
There are periodic normal-form schedules with summed average ages at most $\overline{\Delta}_{\mathrm{ser}}$ and $\overline{\Delta}_{\mathrm{batch}}$, and, on their periodic portions, respective peak individual ages at most $(K+1)T_{\mathrm{u}}-1$ and $2T_{\mathrm{batch}}-1$.
\end{lemma}
\begin{proof}
Serve the users in turn, allocating $T_{\mathrm{u}}$ consecutive slots to each fresh packet. Deliveries reset each user's age to $T_{\mathrm{u}}$ and occur $KT_{\mathrm{u}}$ slots apart for that user. An age process with reset value $R$ and constant interdelivery interval $L$ has mean $R+(L-1)/2$ and peak $R+L-1$. This gives the serial mean $\overline{\Delta}_{\mathrm{ser}}$ and the stated peak.

{For the batch schedule, divide time into frames of $T_{\mathrm{batch}}$ slots. For all $K$ packets in a frame, take the first slot as the nominal generation time and the last as the deadline. Consider any subset of $a$ packets. If $aC_{\mathrm{u}}\leq C_{\mathrm{tot}}$, then $aB\leq T_{\mathrm{batch}}aC_{\mathrm{u}}$. Otherwise, $aB\leq KB\leq T_{\mathrm{batch}}C_{\mathrm{tot}}$. Theorem~\ref{thm:pac-window} thus gives an integer allocation. Repeat it in every frame, generating each packet at first service and decoding it upon completion. This normal-form schedule gives each user one packet per frame. Its ages are bounded by those of the nominal process with $R=L=T_{\mathrm{batch}}$, summed mean $K(3T_{\mathrm{batch}}-1)/2$, and peak $2T_{\mathrm{batch}}-1$.}
\end{proof}

Set $\overline{\Delta}_{\mathrm{base}}=\min\{\overline{\Delta}_{\mathrm{ser}},\overline{\Delta}_{\mathrm{batch}}\}$, $S_{\mathrm{core}}=\lceil\overline{\Delta}_{\mathrm{base}}\rceil$, $S_{\mathrm{out}}=S_{\mathrm{core}}+1$, and $A_{\mathrm{core}}=S_{\mathrm{core}}-(K-1)T_{\mathrm{u}}$. Appendix~\ref{app:age-cap} verifies $A_{\mathrm{core}}\geq T_{\mathrm{u}}$ and collects the explicit constants determining $A$.

Call an actual feasible full state reached at a time $t\geq A_{\mathrm{core}}$ a \emph{core} if its age sum is at most $S_{\mathrm{core}}$. Each core age is at most $A_{\mathrm{core}}=S_{\mathrm{core}}-(K-1)T_{\mathrm{u}}$, and every noncore slot with $t\ge A_{\mathrm{core}}$ costs at least $S_{\mathrm{out}}$. By the baselines and (\ref{eqn:s-a-rep-2}), Appendix~\ref{app:baseline-inclusion} establishes that $\Gc_A$ has a cycle and
\begin{align}
&S_{\mathrm{lb}}\leq \lambda_A\leq \overline{\Delta}_{\mathrm{base}}<S_{\mathrm{out}}. \notag
\end{align}
Thus the minimum in (\ref{eqn:main-1}) is over a nonempty set. By Lemma~\ref{lemma:cycle}, we have $\Delta^*\leq \lambda_A$, with the stated bounds on the period and the reduced denominator. We next establish the reverse inequality.

\conversesubsection{Connecting Core States}\label{sec:connector}
How much of a user's history do we need to reproduce its state? It suffices to replay the service of its latest delivery and its unfinished packet, if any. We use the same argument in Section~\ref{sec:recovery} to construct periodic schedules.
\begin{lemma}[Full-state replay]\label{lem:full-replay}
Let $y$ be a state observed at the end of slot $T$ in a normal-form trace. Suppose all latest delivered packets have positive generation times and all user ages in $y$ are at most an integer $T_{\mathrm{replay}}\le T$. Retain, for each user, its latest delivered packet and its current unfinished packet, if present. Their service in slots $[T-{T_{\mathrm{replay}}}+1:T]$, shifted to $[1:{T_{\mathrm{replay}}}]$, recreates $y$ from any finite user ages at least one after discarding the initial unfinished packets. Every replay allocation is no larger than the corresponding original allocation. In particular, the replay length and retained service do not depend on the number of feasible joint states.
\end{lemma}
\begin{proof}
Let $\delta_k^y$ and $\tau_k^y$ be the ages of user $k$ and its unfinished packet, respectively, in the target state $y$. User $k$'s latest delivered packet was generated in slot $T-\delta_k^y+1\ge T-{T_{\mathrm{replay}}}+1$. Its unfinished packet, if any, was generated in slot $T-\tau_k^y+1>T-\delta_k^y+1$. In normal form, service begins in the generation slot, so the retained window contains all service to these packets. Delete the other allocations and shift the retained ones without changing their order. The shifted generation times are ${T_{\mathrm{replay}}}-\delta_k^y+1\ge1$ for the delivered packet and ${T_{\mathrm{replay}}}-\tau_k^y+1$ for the unfinished packet, if any. Each replayed delivery is therefore fresher than the initial update, whose timestamp is at most zero. Each completed packet receives exactly $B$ symbols. Each new unfinished packet receives the same number of symbols in each relative slot as its counterpart in the original window and remains incomplete. Hence the user ages, unfinished-packet ages, and remaining symbol counts agree with $y$ at the end of the replay. Deleting allocations preserves both the per-user and aggregate constraints.
\end{proof}

\begin{lemma}[Core connector]\label{lemma:connector}
Let $x,y$ be cores reached on normal-form trajectories at times $T_x,T_y\geq A_{\mathrm{core}}$. There is a normal-form $A_{\mathrm{core}}$-slot trajectory from $x$ to $y$ with {cumulative summed age $C_{\mathrm{con}}$ satisfying}
\begin{align}
&C_{\mathrm{con}}\leq A_{\mathrm{core}}S_{\mathrm{core}}+\frac{K}{2}A_{\mathrm{core}}(A_{\mathrm{core}}-1),\label{eqn:connector-1}
\end{align}
and every individual age on this connector is at most $2A_{\mathrm{core}}-1\leq A$.
\end{lemma}
\begin{proof}
{In the target state $y$, every user's age is at most $A_{\mathrm{core}}$. Since $T_y\ge A_{\mathrm{core}}$, each user's latest delivered packet was generated after time zero. Apply Lemma~\ref{lem:full-replay} with $T_{\mathrm{replay}}=A_{\mathrm{core}}$, starting from $x$ after discarding its unfinished packets. This gives a feasible trajectory ending at the full state $y$.}

Each user's age increases by at most one per slot. At replay slot $t<A_{\mathrm{core}}$, the sum of the ages is at most $S_{\mathrm{core}}+Kt$ and each age is at most $A_{\mathrm{core}}+t$. At $t=A_{\mathrm{core}}$, the replay reaches the target core, so the sum is at most $S_{\mathrm{core}}$ and each age is at most $A_{\mathrm{core}}$. Summing over the replay slots, including the terminal slot and excluding the initial state, gives (\ref{eqn:connector-1}). Append the connector to a feasible history ending at $x$. All replay slots then occur after $A_{\mathrm{core}}$, so (\ref{eqn:s-a-rep-2}) holds throughout. The connector therefore lies in $\Gc_A$.
\end{proof}

\conversesubsection{Excursion Replacement}\label{sec:excursion}
Recall that $A=A_{\mathrm{core}}+R_{\mathrm{exc}}-1$, where $R_{\mathrm{exc}}$ is specified in Appendix~\ref{app:age-cap}. We now show that, if a user's age rises this far above $A_{\mathrm{core}}$ between two successive visits to the core, we can replace the excursion by the connector. To account for a possible change in duration, for an interval of length $L$ and cost $C$ we define its excess cost relative to the per-slot cost of interest as $E_\lambda=C-\lambda L$.

\begin{lemma}[Excursion replacement]\label{lemma:excursion}
Between consecutive core times $A_{\mathrm{core}}\leq a<b$, any excursion reaching an age at least $A+1$ can be replaced by the connector of Lemma~\ref{lemma:connector} without increasing $E_\lambda$, for every $\lambda\leq S_{\mathrm{out}}$.
\end{lemma}
\begin{proof}
The excursion consists of slots $(a,b]$ and has length $L=b-a$. Suppose a user's age reaches at least $A+1=A_{\mathrm{core}}+R_{\mathrm{exc}}$ in an interior slot $t^*$. The user's age starts at or below $A_{\mathrm{core}}$ and increases by at most one per slot. Hence the last $R_{\mathrm{exc}}$ slots ending at $t^*$ lie strictly between the cores, with respective lower bounds on the user's age of $A_{\mathrm{core}}+1,\ldots,A_{\mathrm{core}}+R_{\mathrm{exc}}$. The other users contribute at least $(K-1)T_{\mathrm{u}}$ per slot. Thus these $R_{\mathrm{exc}}$ slots cost at least $R_{\mathrm{exc}}S_{\mathrm{core}}+R_{\mathrm{exc}}(R_{\mathrm{exc}}+1)/2$ in total. The terminal core costs at least $S_{\mathrm{lb}}$. The remaining $L-R_{\mathrm{exc}}-1$ slots are noncore. It follows that
\begin{align}
&E_\lambda(\mathrm{exc})\geq R_{\mathrm{exc}}S_{\mathrm{core}}+\frac{R_{\mathrm{exc}}(R_{\mathrm{exc}}+1)}{2}+S_{\mathrm{lb}}-(R_{\mathrm{exc}}+1)\lambda+(L-R_{\mathrm{exc}}-1)(S_{\mathrm{out}}-\lambda) \notag\\*
&\geq R_{\mathrm{exc}}S_{\mathrm{core}}+\frac{R_{\mathrm{exc}}(R_{\mathrm{exc}}+1)}{2}+S_{\mathrm{lb}}-(R_{\mathrm{exc}}+1)\lambda. \label{eqn::excursion-1}
\end{align}
Subtracting the upper bound $A_{\mathrm{core}}S_{\mathrm{core}}+KA_{\mathrm{core}}(A_{\mathrm{core}}-1)/2-A_{\mathrm{core}}\lambda$ on the connector's excess cost from (\ref{eqn::excursion-1}) gives
\begin{align}
&E_\lambda(\mathrm{exc})-E_\lambda(\mathrm{con})
\geq \frac{R_{\mathrm{exc}}(R_{\mathrm{exc}}-1)}{2}-E_{\mathrm{req}}+(R_{\mathrm{exc}}+1-A_{\mathrm{core}})(S_{\mathrm{out}}-\lambda)\geq 0, \label{eqn::excursion-2}
\end{align}
{where $E_{\mathrm{req}}$ is the excess-cost requirement in Appendix~\ref{app:age-cap}. The last inequality follows from the choice of $R_{\mathrm{exc}}$ in that appendix.}
\end{proof}

\conversesubsection{Completing the Converse}\label{sec:complete-converse}
Set $\lambda=\lambda_A$ and $V=|\Vc_A|$. Consider a normal-form trace with normalized initialization and $T>A_{\mathrm{core}}$. List the core times in $[A_{\mathrm{core}}:T]$. {If there are none}, every slot after $A_{\mathrm{core}}$ costs at least $S_{\mathrm{out}}>\lambda$, giving nonnegative excess. Otherwise, divide the interval after $A_{\mathrm{core}}$ into the initial segment through the first core, all complete excursions, and the final segment after the last core. The initial segment is empty if the first core occurs at $A_{\mathrm{core}}$. Otherwise, its last slot costs at least $S_{\mathrm{lb}}$ and each earlier slot costs at least $S_{\mathrm{out}}$, giving excess at least $-(S_{\mathrm{out}}-S_{\mathrm{lb}})$. The final segment has nonnegative excess.

Replace each complete excursion exceeding the cap by a connector. By (\ref{eqn::excursion-2}), the excess cost cannot increase. The connector restores all three coordinates for each user. We can therefore shift subsequent allocations and packet generation times by the same amount, resuming each pending packet at the prescribed symbol. The modified segment between the first and last cores is a walk in $\Gc_A$. Every closed subwalk decomposes into simple cycles of mean at least $\lambda_A$ and has nonnegative excess cost. Removing these subwalks leaves at most $V-1$ edges, each of excess cost at least $S_{\mathrm{lb}}-S_{\mathrm{out}}$. Thus the original complete excursions have total excess cost at least $-(V-1)(S_{\mathrm{out}}-S_{\mathrm{lb}})$. Including the initial and final segments yields
\begin{align}
&\sum_{t=A_{\mathrm{core}}+1}^T\left(\sum_{k=1}^K\delta_k(t)-\lambda_A\right)\geq -V(S_{\mathrm{out}}-S_{\mathrm{lb}}).\notag
\end{align}
The first $A_{\mathrm{core}}$ slots can reduce the excess by at most $S_{\mathrm{out}}A_{\mathrm{core}}$ since costs are nonnegative. This proves (\ref{eqn:main-2}). For $T\leq A_{\mathrm{core}}$, the bound follows from $\lambda_A T\leq S_{\mathrm{out}}A_{\mathrm{core}}$. Proposition~\ref{prop:normal-form} and Corollary~\ref{coro:dominance} extend the bound to every raw-symbol trace and hence every realization of an admissible policy. Uniformity allows us to choose a different trace for each horizon. Taking expectations and applying (\ref{eqn:domin-3}) gives $\Delta^*\geq \lambda_A$. Together with Section~\ref{sec:achievability}, this proves Theorem~\ref{thm:main}.

\subsection{Computation and Optimality Certificates}\label{sec:computation}
For a given user age $\delta$, there is one state with no unfinished packet and at most $(\delta-1)(B-1)$ states with an unfinished packet. Thus
\begin{align}
&|\Sc_A|\le L_A:={}A-T_{\mathrm{u}}+1+\frac{B-1}{2}\bigl[A(A-1)-(T_{\mathrm{u}}-1)(T_{\mathrm{u}}-2)\bigr],\qquad |\Vc_A|\le L_A^K. \notag
\end{align}
The joint constraints in $\Vc_A$ may further reduce the number of vertices. Substituting the age cap gives $|\Vc_{A_{\mathrm{cap}}}|\le[O(BK^5T_{\mathrm{u}}^2)]^K$.
\begin{corollary}[Exact computation for a fixed number of users]\label{cor:fixed-K}
For each fixed $K$, the value $\Dstar$ and an attaining eventually periodic allocation schedule can be computed in time polynomial in the numerical parameters $M,N,B$.
\end{corollary}
\begin{proof}
Let $A=A_{\mathrm{cap}}$, and let $V=|\Vc_A|$ and $E=|\Ec_A|$ denote the vertex and edge counts. We have $V\le[O(BK^5T_{\mathrm{u}}^2)]^K$. For a given service amount, Table~\ref{tab:action_space} allows at most two choices per user, depending on whether the transmitter discards or retains the unfinished packet. Thus we check at most $[2(C_{\mathrm{u}}+1)]^K$ joint actions per vertex, and $E\le V[2(C_{\mathrm{u}}+1)]^K$. For fixed $K$, graph construction takes polynomial time. We give a form of Karp's minimum cycle mean recurrence~\cite{min_cycle_mean} and show how to recover a minimizing cycle.

Let $D_j(v)$ be the least cost of a walk of $j$ edges ending at $v$, starting at any vertex. Set $D_0(v)=0$ for all $v$. For $1\le j\le V$, compute
\begin{align}
&D_j(v)=\min_{e:u\to v}\{D_{j-1}(u)+\mathrm{c}(e)\},\notag
\end{align}
where an empty minimum is $+\infty$. Then
\begin{align}
&\lambda_A=\min_{v:D_V(v)<\infty}\ \max_{0\le j<V}\frac{D_V(v)-D_j(v)}{V-j}.\notag
\end{align}
Indeed, fix a vertex $v$ with $D_V(v)<\infty$. Every suffix of a walk attaining $D_V(v)$ ends at $v$, so all the terms in the maximum are finite. The first repeated vertex on this walk gives a simple cycle, say of length $r$. Removing the cycle leaves a walk of cost at least $D_{V-r}(v)$. Thus the cycle mean is at most $(D_V(v)-D_{V-r}(v))/r$, and the maximum is at least $\lambda_A$.

For the reverse inequality, subtract $\lambda_A$ from each edge cost. Let $d(v)$ be the least shifted cost of any walk ending at $v$. Since every cycle has nonnegative shifted cost, a walk of fewer than $V$ edges attains $d(v)$. For each edge $e:u\to v$, we have $d(v)-d(u)\le\mathrm{c}(e)-\lambda_A$. On a minimizing cycle both sides sum to zero, so equality holds on every edge. Start with a walk attaining $d(u)$ at a vertex $u$ of this cycle and follow the cycle until the walk has $V$ edges. At its endpoint $v$, we have $D_V(v)-V\lambda_A=d(v)\le D_j(v)-j\lambda_A$ for every $j<V$. Hence the maximum at this $v$ is at most $\lambda_A$.

Store one predecessor for each finite entry with $j\ge1$. For a vertex attaining the outer minimum, trace back a cheapest $V$-edge walk. By the first inequality above, the cycle found at the first repetition has mean $\lambda_A$. Lemma~\ref{lemma:cycle} implements it after at most $A$ startup slots. Each round scans the $E$ edges, and only vertices with an incoming edge need to be considered for $j\ge1$. Thus the recurrence and the final comparisons take $O(VE)$ arithmetic operations. Each finite walk cost in the recurrence is an integer at most $VKA$, so the ratios can be compared exactly by cross multiplication.
\end{proof}

\begin{remark}[Potential certificates]\label{rem:potential}
Finding a minimum-mean cycle can be costly when the graph is large. A given cycle yields an achievable value, and a state potential can certify a matching lower bound. Fix $A\ge A_{\mathrm{cap}}$ and a candidate lower bound $\lambda\in\Rb$. A function $H:\Vc_A\to\Rb$ satisfying
\begin{align}
&\mathrm{c}(e)-\lambda\ge H(v')-H(v),\qquad e:v\to v',\quad e\in\Ec_A,\notag
\end{align}
certifies $\Delta^*\ge\lambda$. Summing around a cycle cancels the potential differences. The graph contains a minimizing cycle from Theorem~\ref{thm:main}, and every cycle is executable, so its minimum cycle mean still equals the coding optimum. A cycle of mean $\lambda$ then certifies equality. Verification requires evaluating the proposed cycle mean and checking the inequality once per edge, including those outside the cycle. An analytical potential may permit a proof by transition type without enumerating the states. Finding the potential remains part of the construction. Section~\ref{subsec:global-overtaking} gives a separate uniform converse using a potential on clipped physical traces.
\end{remark}

\section{Short Near-Optimal Periodic Schedules}\label{sec:recovery}
The period bound in Theorem~\ref{thm:main} grows with the number of joint states. How long a period suffices to approach the optimum? A segment of a low-cost trace may begin with a nearly complete packet, finish it, and end with an empty buffer. Repeating its allocations from the empty buffer would then miss that delivery. We show how to select a segment and restore its initial state at a bounded cost. This yields bounds on the finite-horizon error and the period for every positive integer tuple $(K,M,N,B)$ with $T_{\mathrm{u}}\ge1$.

\subsection{{Reconstructing and Connecting Low-Age States}}\label{subsec:recovery-bridge}
The serial schedule in Lemma~\ref{lemma:baseline} has period $KT_{\mathrm{u}}$ and summed average AoI $\overline\Delta_{\mathrm{ser}}$. We call a state \emph{low-age} if the summed age is at most $\lceil\overline\Delta_{\mathrm{ser}}\rceil$. This threshold can exceed $S_{\mathrm{core}}$, which uses the better of the two baselines.

We connect two such states by a bridge. Define its length, cumulative-age bound, and the resulting correction term by
\begin{align}
&T_{\mathrm{br}}:=KT_{\mathrm{u}}+\lceil\overline\Delta_{\mathrm{ser}}\rceil,\label{eq:recovery-constants}\\*
&C_{\mathrm{br}}:=T_{\mathrm{br}}\lceil\overline\Delta_{\mathrm{ser}}\rceil
+\frac{K T_{\mathrm{br}}(T_{\mathrm{br}}+1)}{2},\label{eq:recovery-bridge-cost-constant}\\*
&E_{\mathrm{rec}}:=C_{\mathrm{br}}+
\lceil\overline\Delta_{\mathrm{ser}}\rceil
\bigl(\lceil\overline\Delta_{\mathrm{ser}}\rceil+1\bigr)
=O(K^5T_{\mathrm{u}}^2).\label{eq:recovery-correction}
\end{align}
Since $\overline\Delta_{\mathrm{ser}}=O(K^2T_{\mathrm{u}})$, we have $T_{\mathrm{br}}=O(K^2T_{\mathrm{u}})$ and $C_{\mathrm{br}}=O(K^5T_{\mathrm{u}}^2)$. In particular, neither the duration nor the cost bound depends on the number of joint states.

\begin{lemma}[Bridge between observed low-age states]\label{lem:observed-bridge}
Let $x,y$ be low-age states observed in normalized normal-form traces, with each user's latest delivered packet generated at a positive time. There is a feasible $T_{\mathrm{br}}$-slot trajectory from $x$ to the complete state $y$, of cumulative summed age at most $C_{\mathrm{br}}$. The target $y$ can also be initialized from empty buffers and finite user ages at least one in $\lceil\overline\Delta_{\mathrm{ser}}\rceil$ slots.
\end{lemma}
\begin{proof}
Starting from $x$, complete the pending packets one at a time without starting new packets. Each user requires at most $T_{\mathrm{u}}$ slots. Idle if necessary so that this phase lasts $KT_{\mathrm{u}}$ slots. All buffers are now empty. Since each user age in $y$ is at most $\lceil\overline\Delta_{\mathrm{ser}}\rceil$, Lemma~\ref{lem:full-replay} allows us to reconstruct $y$ in that many additional slots. If $y$ was observed earlier, prepend idle slots to the observed trace before replaying the service of the latest delivered and pending packets. Their shifted generation times remain positive. After $T_{\mathrm{br}}$ slots, the user ages, pending packet ages, and remaining sizes all agree with $y$.

In both phases, each user's age increases by at most one per slot. Since the initial sum of the ages is at most $\lceil\overline\Delta_{\mathrm{ser}}\rceil$, the cumulative summed age along the bridge is at most
\begin{align}
&\sum_{t=1}^{T_{\mathrm{br}}}
\bigl(\lceil\overline\Delta_{\mathrm{ser}}\rceil+Kt\bigr)
=T_{\mathrm{br}}\lceil\overline\Delta_{\mathrm{ser}}\rceil
+\frac{K T_{\mathrm{br}}(T_{\mathrm{br}}+1)}2=C_{\mathrm{br}}.\notag
\end{align}
If we start with empty buffers, it suffices to carry out the second phase. In either case, we obtain the allocations directly from the pending packets and the observed trace, without enumerating the joint states.
\end{proof}

When $B\le C_{\mathrm{u}}$, one slot suffices to deliver a packet. Sharing the transmit dimensions can still leave a packet unfinished if $B>1$. The first phase then completes each pending packet in one slot. In \eqref{eq:recovery-constants}--\eqref{eq:recovery-correction}, we then have $\overline\Delta_{\mathrm{ser}}=K(K+1)/2$, $T_{\mathrm{br}}=K(K+3)/2$, and $E_{\mathrm{rec}}=O(K^5)$. The same construction thus covers this case.

We choose both endpoints after slot $\lceil\overline\Delta_{\mathrm{ser}}\rceil$ of a normalized trace. At any such low-age state in slot $t$, each user must have received an update generated after time zero. Otherwise its age would be $t+1>\lceil\overline\Delta_{\mathrm{ser}}\rceil$.

\subsection{Finite-Horizon Approximation}\label{subsec:finite-horizon}
Fix a positive integer $H$ and a feasible normalized raw trace $F$ of length $H$ starting with empty buffers. Let $\delta_k^F(t)$ denote the end-of-slot age of user $k$ under this trace. Define its cumulative summed age, the minimum finite-horizon cost, and the normalized optimal value by
\begin{align}
&C_H(F):=\sum_{t=1}^H\sum_{k=1}^K\delta_k^F(t),\qquad C_H^*:=\min_F C_H(F),\qquad v_H:=\frac{C_H^*}{H}.\notag
\end{align}
By Proposition~\ref{prop:normal-form}, it suffices to consider normal-form traces. Start with $z_k=(1,0,0)$ for every user. In each slot, extend the retained traces using Table~\ref{tab:action_space} and the per-user and total service constraints, without requiring the states to belong to $\Vc_A$. Among traces ending in the same full state at the same time, keep one of least cumulative cost. This is sufficient since they admit the same continuations with the same future costs. After $H$ slots, the smallest retained cost is $C_H^*$. We may delete all service to packets still unfinished at the horizon.

\begin{theorem}[Uniform finite-horizon approximation]\label{thm:finite-horizon-rate}
For every $H\ge1$,
\begin{align}
&0\le\Delta^*-v_H\le\frac{E_{\mathrm{rec}}}{H}.\label{eq:general-horizon}
\end{align}
\end{theorem}
\begin{proof}
\emph{Lower bound on the infinite-horizon optimum.} In an $H$-slot block of a normalized raw trace, delete the service of packets generated before the block or unfinished at its end. Replay the remaining allocations from empty buffers and unit ages. Until a user's first retained delivery, its replay age is $t+1$, measured from the start of the block. Its original age is at least as large since its latest update predates the block. Thereafter the freshest timestamps agree up to the time shift. Thus the original block costs at least as much as the replay, and hence at least $C_H^*$.

For any admissible coding policy, Corollary~\ref{coro:dominance} gives a dominating normalized raw trace on each finite horizon. Partition this trace into complete $H$-slot blocks and a remainder of nonnegative cost. Taking expectations and upper limits as in \eqref{eqn:domin-3} yields $v_H\le\Delta(\pi)$ for every policy. Hence
\begin{align}
&v_H\le\Delta^*\le\overline\Delta_{\mathrm{ser}}
\le\lceil\overline\Delta_{\mathrm{ser}}\rceil.\notag
\end{align}
The comparison trace may vary with the horizon.

\emph{Uniform bound on the finite-horizon deficit.} Consider a normalized normal-form trace $F$ of length $H$ and cumulative summed age $C_H(F)$. Subtract $\Delta^*$ from each slot cost to obtain a total reduced cost of $C_H(F)-H\Delta^*$. The reduced cost of each slot is at least $-\lceil\overline\Delta_{\mathrm{ser}}\rceil$. Thus, for $H\le\lceil\overline\Delta_{\mathrm{ser}}\rceil$, the deficit over the entire trace is at most $\lceil\overline\Delta_{\mathrm{ser}}\rceil^2$.

For a longer trace, apply the same bound to the first $\lceil\overline\Delta_{\mathrm{ser}}\rceil$ slots. Subsequent slots outside the low-age set have nonnegative reduced cost. If there are later visits to this set, let $a,b$ denote the first and last visit times. Account for slot $a$ separately, at a reduced cost of at least $-\lceil\overline\Delta_{\mathrm{ser}}\rceil$. Between the states at $a$ and $b$, retain slots $a+1,\ldots,b$ and return to the first state using Lemma~\ref{lem:observed-bridge}.

Repeating the segment and bridge after initialization gives a policy of average cost at least $\Delta^*$. Hence their combined reduced cost is nonnegative. Since the bridge costs at most $C_{\mathrm{br}}$, the segment has reduced cost at least $-C_{\mathrm{br}}$, even if $a=b$ and the segment is empty. Including the initial interval, slot $a$, and the other omitted slots gives
\begin{align}
&C_H(F)-H\Delta^*
\ge-\lceil\overline\Delta_{\mathrm{ser}}\rceil^2
-\lceil\overline\Delta_{\mathrm{ser}}\rceil-C_{\mathrm{br}}
=-E_{\mathrm{rec}}.\notag
\end{align}
If there is no later visit to the low-age set, the bound for the initial interval suffices. Normal-form dominance extends the inequality to every raw trace. Applying it to a finite-horizon minimizer and using $v_H\le\Delta^*$ gives \eqref{eq:general-horizon}.
\end{proof}

Thus, apart from the initial slots and the first visit, the saving relative to $H\Delta^*$ cannot exceed the cost of returning to the initial state of the segment.

\subsection{Constructing a Periodic Policy from a Finite Trace}\label{subsec:periodic-recovery}
Removing high-age slots from the two ends of the trace reduces its cost but also shortens the period. We must account for both changes when bounding the average AoI.

\begin{theorem}[Executable periodic recovery]\label{thm:general-recovery}
Consider a feasible raw-symbol trace starting with unit ages and empty buffers. If its average cost is $v\le\lceil\overline\Delta_{\mathrm{ser}}\rceil$ and its length is $H\ge E_{\mathrm{rec}}-KT_{\mathrm{u}}+1$, we can convert the trace into a schedule with period $P$ and summed average AoI $\mu$ satisfying
\begin{align}
&P\le H+KT_{\mathrm{u}}-1,\qquad \mu\le v+\frac{E_{\mathrm{rec}}}{H+KT_{\mathrm{u}}-1}. \label{eq:general-recovery}
\end{align}
The schedule repeats after $\lceil\overline\Delta_{\mathrm{ser}}\rceil$ initialization slots. The conversion takes time polynomial in the supplied trace length and the numerical system parameters.
\end{theorem}
\begin{proof}
Convert the supplied trace to normal form and let $v$ denote the resulting average cost. Since the conversion cannot increase this average, the bound below also holds with the original average. As $C_{\mathrm{br}}\ge KT_{\mathrm{u}}$, the assumed horizon satisfies
\begin{align}
&H>\lceil\overline\Delta_{\mathrm{ser}}\rceil
\bigl(\lceil\overline\Delta_{\mathrm{ser}}\rceil+1\bigr).\notag
\end{align}
The trace must visit the low-age set after time $\lceil\overline\Delta_{\mathrm{ser}}\rceil$. Otherwise, the remaining slots alone would cost at least
\begin{align}
&\bigl(\lceil\overline\Delta_{\mathrm{ser}}\rceil+1\bigr)
\bigl(H-\lceil\overline\Delta_{\mathrm{ser}}\rceil\bigr)
>H\lceil\overline\Delta_{\mathrm{ser}}\rceil,\notag
\end{align}
contradicting the assumed upper bound on the average cost.

Let $a,b$ be the first and last such times. We keep the $b-a$ slots between these visits and append a bridge from the state at $b$ back to the state at $a$. Let
\begin{align}
&z:=\bigl(a-\lceil\overline\Delta_{\mathrm{ser}}\rceil-1\bigr)+(H-b)\notag
\end{align}
count the high-age slots removed before and after this segment, excluding the initial interval and slot $a$. The resulting closed trajectory has length
\begin{align}
&P=b-a+T_{\mathrm{br}}=H+KT_{\mathrm{u}}-1-z>0.\notag
\end{align}
Subtract $v$ from each slot cost, so the normal-form trace has total reduced cost zero. Its first $\lceil\overline\Delta_{\mathrm{ser}}\rceil$ slots contribute at least $-\lceil\overline\Delta_{\mathrm{ser}}\rceil^2$ in total, and slot $a$ contributes at least $-\lceil\overline\Delta_{\mathrm{ser}}\rceil$. Each of the $z$ other deleted slots contributes at least one. Hence the reduced cost of the retained segment is at most
\begin{align}
&\lceil\overline\Delta_{\mathrm{ser}}\rceil
\bigl(\lceil\overline\Delta_{\mathrm{ser}}\rceil+1\bigr)-z.\notag
\end{align}
The reduced cost of the bridge is at most $C_{\mathrm{br}}$. Denoting the average cost of the closed trajectory by $\mu$, we obtain $P(\mu-v)\le E_{\mathrm{rec}}-z$. Since $H+KT_{\mathrm{u}}-1\ge E_{\mathrm{rec}}$,
\begin{align}
&\mu-v\le
\frac{E_{\mathrm{rec}}-z}{H+KT_{\mathrm{u}}-1-z}
\le\frac{E_{\mathrm{rec}}}{H+KT_{\mathrm{u}}-1}.\notag
\end{align}
Indeed, clearing the positive denominators gives $z(H+KT_{\mathrm{u}}-1-E_{\mathrm{rec}})\ge0$. Each high-age slot removed saves at least one unit of reduced cost, offsetting the effect of shortening the period.

Initialize the state at $a$ by replay and repeat the closed trajectory. Each period restores the progress on all pending packets as well as the user ages. Thus the same actions remain feasible and each user's time-average age exists. Converting the trace to normal form, selecting the endpoints, serving pending packets serially, and replaying the required service take polynomial time in the trace length and numerical system parameters. This proves \eqref{eq:general-recovery} and the initialization claim.
\end{proof}

\begin{corollary}[Short additive-accuracy schedules]\label{cor:short-period}
For $0<\varepsilon\le1$, there is a schedule with summed average AoI at most $\Delta^*+\varepsilon$ that, after initialization, repeats with period at most $\lceil E_{\mathrm{rec}}/\varepsilon\rceil$.
\end{corollary}
\begin{proof}
Choose an optimal normalized finite trace of length $H=\lceil E_{\mathrm{rec}}/\varepsilon\rceil-KT_{\mathrm{u}}+1$. This horizon satisfies the condition in Theorem~\ref{thm:general-recovery}, and Theorem~\ref{thm:finite-horizon-rate} gives $v_H\le\Delta^*\le\lceil\overline\Delta_{\mathrm{ser}}\rceil$. The recovered policy therefore has the stated period bound and summed average age at most $\Delta^*+\varepsilon$.
\end{proof}

\begin{remark}[Representation length and optimization]\label{rem:recovery-optimization}
The corollary bounds the period. The number of states retained in the finite-horizon calculation can still grow exponentially with $K$. For $H\ge E_{\mathrm{rec}}-KT_{\mathrm{u}}+1$ and $\eta\ge0$, a trace of average cost at most $v_H+\eta$ gives a total error of at most $\eta+E_{\mathrm{rec}}/(H+KT_{\mathrm{u}}-1)$ after recovery if it meets the average-cost threshold. To enforce the threshold, compare this trace with the best normalized $H$-slot block among the $KT_{\mathrm{u}}$ phases of the serial schedule and retain the cheaper trace. By averaging, some block costs at most $H\overline\Delta_{\mathrm{ser}}$. Deleting packets that cross its boundaries and normalizing cannot increase this cost. Thus we can meet the threshold without increasing the error. Whether we can find such a trace in polynomial time when $K$ varies remains open.

\end{remark}

\begin{remark}[Sharpness of the finite-horizon rate]\label{rem:horizon-sharpness}
For $(K,M,N,B)=(1,1,1,2)$, the age is two in the first slot. Thereafter, it is at least two upon delivery and at least three otherwise. At most $\lfloor H/2\rfloor$ packets can be delivered. Serving successive packets without idling attains the resulting bound, giving
\begin{align}
&C_H^*=3H-1-\lfloor H/2\rfloor,\qquad \Delta^*=\frac52,\qquad\Delta^*-v_H=
\begin{cases}
1/H,&H\text{ even},\\
1/(2H),&H\text{ odd}.
\end{cases} \notag
\end{align}
As $H\to\infty$, the counting bound and the period-two allocation yield the same optimum $5/2$. Thus the error of the uncorrected finite-horizon value can be of order $1/H$. This establishes sharpness in $H$ alone. The optimal dependence on the system parameters remains open.
\end{remark}

We next return to the optimal cycles. The analysis is independent of the finite-horizon construction.

\section{{Structure of Optimal Schedules}}\label{sec:structure}
By Theorem~\ref{thm:main}, some cycle attains the optimum over all admissible coding policies. Thus we can establish optimality without enumerating the joint states if we can lower bound the mean of every full-state cycle and construct a schedule attaining the bound. We first ask when every delivered packet can have minimum duration with no unused capacity or discarded service. We then study the order of deliveries across users.
\subsection{Packet Durations and Interdelivery Intervals}\label{subsec:cycle-defects}
Remark~\ref{rem:potential} shows how to verify the optimality of a given cycle using a state potential. To construct a schedule, we use a different observation. Upon delivery, a user's AoI is reset to the duration of the packet. For a fixed interdelivery interval, each additional slot of packet duration increases the AoI by one throughout that interval.

Throughout this section, suppose $B>C_{\mathrm{u}}$, i.e., $T_{\mathrm{u}}\ge2$. Consider a normal-form schedule in which the complete state and the actions repeat every $P$ slots. Denote the corresponding closed state trajectory by $\Gamma$. For each of the $J$ deliveries in a period, let $R_j$ be the number of slots from generation through delivery, including pauses, and let $\ell_j$ be the number of slots until the next delivery to the same user, measured cyclically. Since each user's AoI returns to its initial value, each user receives at least one update per period.

\begin{theorem}[Exact decomposition of excess age]\label{prop:cycle-defects}
For an integer $\kappa\ge1$, define
\begin{align}
&a_\kappa=\frac{\kappa(\kappa+1)}2,\qquad \Lambda_\kappa=K({T_{\mathrm{u}}}+\kappa)-\frac{C_{\mathrm{tot}}}{B}a_\kappa. \label{eq:cycle-lower-bound}
\end{align}
The quantity $\Lambda_\kappa$ is a candidate lower bound on the summed average AoI, indexed by the integer gap parameter $\kappa$. The total age cost $C_\Gamma$ over the period satisfies
\begin{align}
&C_\Gamma-P\Lambda_\kappa
={}\sum_{j=1}^J\left[(R_j-{T_{\mathrm{u}}})\ell_j+
\frac{(\ell_j-\kappa)(\ell_j-\kappa-1)}2\right]\notag\\*
&\quad+\frac{a_\kappa}{B}(C_{\mathrm{tot}} P-BJ)\ge0.\label{eq:cycle-defects}
\end{align}
Consequently $\Dstar\ge\Lambda_\kappa$. The strongest bound in this family is attained at $\kappa=\lfloor KB/C_{\mathrm{tot}}\rfloor$. A periodic normal-form schedule attains this bound if and only if every delivered packet has duration ${T_{\mathrm{u}}}$, every interdelivery interval is $\kappa$ or $\kappa+1$, and all capacity is used with no discarded service.
\end{theorem}
\begin{proof}
Summing the ages from delivery $j$ up to, but excluding, the next delivery to the same user, we obtain
\begin{align}
&R_j\ell_j+\frac{\ell_j(\ell_j-1)}2
={}({T_{\mathrm{u}}}+\kappa)\ell_j-a_\kappa+(R_j-{T_{\mathrm{u}}})\ell_j\nonumber\\*
&\quad+\frac{(\ell_j-\kappa)(\ell_j-\kappa-1)}2.
\notag
\end{align}
For each user, these intervals partition the period, so $\sum_j\ell_j=KP$. To account for service across period boundaries, let $v_t$ denote the full state at the end of slot $t$, with $v_P=v_0$, and let
\begin{align}
&W(v):=\sum_{k:w_k>0}(B-w_k)\notag
\end{align}
denote the number of symbols already sent for packets that are still unfinished. If a transition uses $U(t)$ symbols, completes $n(t)$ packets, and discards $D(t)$ previously sent symbols, then
\begin{align}
&U(t)=Bn(t)+W(v_t)-W(v_{t-1})+D(t).\notag
\end{align}
This also holds if one packet finishes and another starts in the same slot. Since the amount of unfinished service returns to its initial value, summing over the period yields
\begin{align}
&C_{\mathrm{tot}} P-BJ=\sum_{t=1}^P[C_{\mathrm{tot}}-U(t)]+\sum_{t=1}^P D(t)\ge0.\notag
\end{align}
Combining the age and service identities gives \eqref{eq:cycle-defects}. Each term on the right is nonnegative, since $R_j\ge {T_{\mathrm{u}}}$, the two gap factors are consecutive integers, and $a_\kappa>0$. Equality holds precisely when every term vanishes. Applying the identity to a minimizing cycle in Theorem~\ref{thm:main} gives the lower bound for all admissible coding policies. Finally, the difference
\begin{align}
&\Lambda_{\kappa+1}-\Lambda_\kappa
=K-C_{\mathrm{tot}}(\kappa+1)/B\notag
\end{align}
shows that $\kappa=\lfloor KB/C_{\mathrm{tot}}\rfloor$ maximizes the bound. This choice is at least one since $B>C_{\mathrm{u}}$ and $C_{\mathrm{tot}}\le KC_{\mathrm{u}}$. When $KB/C_{\mathrm{tot}}$ is an integer, the preceding integer, if positive, gives the same bound. At equality, $BJ=C_{\mathrm{tot}}P$. In the integer case the mean gap is therefore $KP/J=\kappa$, so every gap must equal $\kappa$.
\end{proof}

To attain $\Lambda_\kappa$, every delivered packet must have minimum duration, each interdelivery interval must belong to $\{\kappa,\kappa+1\}$, and every available dimension must carry a symbol of a packet that is eventually delivered. We first identify a regime where these requirements conflict. In Section~\ref{subsec:cyclic-flow}, we construct schedules that meet all three.

\subsection{A Bound on the Rate of Minimum-Duration Deliveries}\label{subsec:concurrency}
Can we deliver every packet in the minimum number of slots and sustain full useful throughput, as required for equality in Theorem~\ref{prop:cycle-defects}? We count overlapping packet windows to bound the rate of such deliveries. A rate bound below $C_{\mathrm{tot}}/B$ yields a strictly tighter converse.

\begin{theorem}[Minimum-duration delivery rate]\label{thm:concurrency}
Suppose $K\ge2$, $N<M<2N$, and $B>N$. Here $C_{\mathrm{u}}=N$ and $C_{\mathrm{tot}}=M$. Assume
\begin{align}
&D_0:=B-{T_{\mathrm{u}}}(M-N)>0,\qquad \theta:=\frac{2N-M}{D_0}. \notag
\end{align}
For a periodic normal-form schedule, let $J_{T_{\mathrm{u}}}$ count deliveries of duration exactly ${T_{\mathrm{u}}}$ in a period of length $P$. Then
\begin{align}
&J_{T_{\mathrm{u}}}/P\le\theta.\label{eq:min-duration-rate}
\end{align}
With $\kappa=\lfloor KB/M\rfloor$ and $\Lambda_\kappa$ from \eqref{eq:cycle-lower-bound}, the optimum over all admissible precoding policies satisfies
\begin{align}
&\Dstar\ge\Lambda_\kappa+\left[\frac MB-\theta\right]_+,\qquad [x]_+:=\max\{x,0\}. \notag
\end{align}
In particular, if $\theta<M/B$, minimum-duration delivery and full useful throughput cannot both hold.
\end{theorem}
\begin{proof}
Consider only packets of duration ${T_{\mathrm{u}}}$. Let $n_t$ count their windows covering each slot, including copies that cross a period boundary. Then $\sum_{t=1}^P n_t={T_{\mathrm{u}}}J_{T_{\mathrm{u}}}$. In slot $t$, these packets can receive at most $\min\{M,Nn_t\}$ symbols in total. Counting windows in place of distinct users can only increase this upper bound. For every nonnegative integer $n$,
\begin{align}
&\min\{M,Nn\}\le(M-N)n+(2N-M).\notag
\end{align}
Equality holds for $n=1,2$. For $n=0$, the right-hand side is positive, and for $n\ge2$, it is at least $M$. Summing the service bound over a period gives
\begin{align}
&BJ_{T_{\mathrm{u}}}\le {T_{\mathrm{u}}}(M-N)J_{T_{\mathrm{u}}}+(2N-M)P,\notag
\end{align}
which proves \eqref{eq:min-duration-rate}.

Each delivery with $R_j>{T_{\mathrm{u}}}$ contributes at least one to the duration penalty $(R_j-{T_{\mathrm{u}}})\ell_j$. Since $a_\kappa\ge1$ and $MP/B-J\ge0$, Theorem~\ref{prop:cycle-defects} gives
\begin{align}
&C_\Gamma-P\Lambda_\kappa
\ge (J-J_{T_{\mathrm{u}}})+a_\kappa(MP/B-J)\ge MP/B-J_{T_{\mathrm{u}}}\ge (M/B-\theta)P. \notag
\end{align}
Since the excess age on the left-hand side is nonnegative, we can take the larger of the two lower bounds. By Theorem~\ref{thm:main}, it suffices to apply this bound to a minimizing cycle. In particular, we need not assume that replacing a linear code by a raw-symbol schedule preserves the duration of each packet.
\end{proof}

For example, if $K\ge2$, $(M,N)=(3,2)$, and $B\ge4$, then $\theta=1/(B-\lceil B/2\rceil)<3/B$. Thus a periodic normal-form schedule that sustains full useful throughput must deliver some packets with duration greater than $T_{\mathrm{u}}$. The bound leaves open how an optimal schedule trades off the two requirements.

\subsection{Constructing Optimal Schedules by Cyclic Flow}\label{subsec:cyclic-flow}
We first prescribe the generation and delivery times and then test whether each packet can receive enough symbols within its window. Set $\kappa=\lfloor KB/C_{\mathrm{tot}}\rfloor$. Appendix~\ref{app:cyclic-flow} gives a balanced cyclic calendar with base period $T_{\mathrm{cyc}}$ and $J_{\mathrm{cyc}}$ packet types. We reserve positive service at both ends of each window. When $\kappa\ge T_{\mathrm{u}}$, windows for the same user are disjoint. An integral flow meeting the remaining demand of every packet then gives a schedule satisfying all three equality conditions.
\begin{theorem}[Constructive optimality certificate]\label{thm:cyclic-flow}
If $\kappa\ge T_{\mathrm{u}}\ge2$ and the residual network in Appendix~\ref{app:cyclic-flow} passes its flow test, then
\begin{align}
&\Dstar=K({T_{\mathrm{u}}}+\kappa)-\frac{{C_{\mathrm{tot}}}\kappa(\kappa+1)}{2B}.\notag
\end{align}
The test uses $O(B+{C_{\mathrm{tot}}})$ vertices and $O({C_{\mathrm{tot}}}B)$ arcs, independent of $K$ once ${C_{\mathrm{tot}}}$ is specified. It constructs an integer allocation with labeled period
\begin{align}
&P=\frac{K}{\gcd(K,{J_{\mathrm{cyc}}})}{T_{\mathrm{cyc}}}<2KB.\label{eq:cyclic-period}
\end{align}
It is therefore polynomial in numerical system parameters, including the cost of writing the labeled schedule.
\end{theorem}

Appendix~\ref{app:cyclic-flow} gives the construction and proof. The test is sufficient for optimality. If it fails, an optimal schedule may still use a different delivery order or longer packet durations.

In the following family, we can specify the symbol allocations explicitly. The resulting schedule attains the lower bound for arbitrarily large minimum packet durations.\label{subsec:multistage}
\begin{theorem}[Multistage exact family]\label{thm:multistage}
Choose integers $d\ge1$, $T_{\mathrm{u}}\ge2$, and $K\ge3$. For
\begin{align}
&(M,N,B)=(4d,2d,(2{T_{\mathrm{u}}}-1)d),\qquad \kappa=\left\lfloor\frac{K(2{T_{\mathrm{u}}}-1)}4\right\rfloor, \notag
\end{align}
the minimum summed average age is
\begin{align}
&\Dstar=K({T_{\mathrm{u}}}+\kappa)-\frac{2\kappa(\kappa+1)}{2{T_{\mathrm{u}}}-1}.\label{eq:multistage-value}
\end{align}
An explicit integer schedule has period
\begin{align}
&P=\frac{K}{\gcd(K,4)}(2{T_{\mathrm{u}}}-1).\notag
\end{align}
The minimum packet duration is indeed $T_{\mathrm{u}}$, and every delivered packet has this duration. For ${T_{\mathrm{u}}}\ge3$, the family has $B>M$.
\end{theorem}
\begin{proof}[Proof sketch]
Group the symbols into bundles of size $d$ and choose four balanced completion phases in a period of $2{T_{\mathrm{u}}}-1$ slots. Each window has length ${T_{\mathrm{u}}}$. Assigning two bundles per active packet in each slot overloads exactly two slot residues, each covered by three windows. At each residue, reduce two allocations by one bundle each, choosing the packets so that each loses exactly one bundle over its window. Each packet then receives $2{T_{\mathrm{u}}}-1$ bundles and each slot carries four. Appendix~\ref{app:multistage-proof} verifies the cyclic-flow conditions for both residue cases.
\end{proof}

Appendix~\ref{app:multistage-proof} illustrates the allocation for $(3,4,2,5)$, for which the minimum summed average AoI is $66/5$.

\subsection{Packet Overtaking}\label{subsec:overtaking}
Suppose the transmitter can complete only one of two pending packets for different users. Should it complete the earlier one? We say that a packet overtakes another if it is generated later and delivered earlier. We first compare two paths of equal length with the same complete endpoints and then give a globally optimal schedule with overtaking in a different two-user system.

\subsubsection{Local Exchange}\label{subsec:local-exchange}
For $(K,M,N,B)=(2,3,2,4)$, start with empty buffers and user ages $(1,1)$. Allocate $(2,0)$ symbols in slot 1 and $(0,2)$ in slot 2 to packets $P$ and $Q$, respectively. Each packet is generated in the slot in which it first receives service. At the end of slot 2,
\begin{align}
&z_1=(3,2,2),\qquad z_2=(3,1,2). \notag
\end{align}
Both users have the same AoI and need the same number of symbols, but the second packet is fresher. We compare two-slot paths to the state
\begin{align}
&z_1=(4,0,0),\qquad z_2=(3,0,0). \notag
\end{align}
\begin{proposition}[A strict two-user path exchange]\label{prop:small-overtaking}
The overtaking continuation in Table~\ref{tab:small-overtaking-exchange} has minimum two-slot cost 13 between these complete states. The displayed earlier-packet-first continuation costs 14 and cannot occur on a minimum-mean cycle of any graph containing both paths.
\end{proposition}
\begin{table}[H]\centering\small
\caption{Two continuations from the same state at the end of slot 2. Each pair gives the values for (user 1, user 2). The cost is the summed AoI over slots 3 and 4.}\label{tab:small-overtaking-exchange}
\begin{tabular}{@{}l cc cc r@{}}\toprule
Completion order & Allocation at 3 & Allocation at 4 & Ages at 3 & Ages at 4 & Cost\\\midrule
$Q$ then $P$ & $(1,2)$ & $(1,0)$ & $(4,2)$ & $(4,3)$ & 13\\
$P$ then $Q$ & $(2,1)$ & $(0,1)$ & $(3,4)$ & $(4,3)$ & 14\\\bottomrule
\end{tabular}
\end{table}
\begin{proof}
Both packets must finish to reach the prescribed state. They need four more symbols, but the next slot can carry only three. Completing $Q$ first gives a summed age of six in that slot. Completing $P$ first gives seven. Otherwise the sum is eight, since a fresh packet cannot finish in the slot. The last slot costs seven in all cases, so the first row attains the minimum $6+7=13$. If the cost-14 path appeared on a minimum-mean cycle, replacing it by the first path would give a closed walk of smaller mean. This walk would contain a cycle of smaller mean, a contradiction.
\end{proof}
Completing user $k$'s pending packet gives age $\tau_k+1$ in place of $\delta_k+1$. The saving $\delta_k-\tau_k$ is larger for the fresher packet here. Since the two paths end in the same state, this gain incurs no additional cost in subsequent slots. This comparison depends on the common endpoint and does not justify a general greedy rule. Both paths have peak age four and are present for any cap $A\ge4$.

\subsubsection{Overtaking in a Globally Optimal Schedule}\label{subsec:global-overtaking}
The preceding exchange rules out one transmission order between two given states. We now show that overtaking can occur on a cycle that attains the minimum summed average AoI over all admissible policies.
\begin{proposition}[Globally optimal two-user overtaking]\label{prop:overtaking}
For $(K,M,N,B)=(2,9,7,12)$,
\begin{align}
&\Dstar(2,9,7,12)=\frac{55}{8}.\label{eq:overtaking-value}
\end{align}
An attaining normal-form schedule has a 16-slot labeled period and contains packets $P,Q$ for different users with $g_P<g_Q<d_Q<d_P$, where $g_P,g_Q$ are their generation slots and $d_P,d_Q$ are their delivery slots. Moreover, every normalized normal-form trace satisfies
\begin{align}
&C_T:=\sum_{t=1}^T\bigl(\delta_1(t)+\delta_2(t)\bigr)
\ge\frac{55}{8}T-13,\qquad T\ge1.\label{eq:overtaking-converse}
\end{align}
The finite-horizon dominance in Section~\ref{sec:reduction} transfers this bound to the admissible coding class.
\end{proposition}

\paragraph{Attaining allocation and overtaking}
Here $C_{\mathrm{u}}=7$, $C_{\mathrm{tot}}=9$, and $T_{\mathrm{u}}=2$. Starting with empty buffers and ages $(2,3)$, we apply the allocations in Table~\ref{tab:global-overtaking}. For each user, we serve the pending packet first and use any remaining symbols to start a fresh one in the same slot. Both capacity constraints are satisfied.

\begin{table}[H]\centering\small
\caption{An eight-slot block of an optimal schedule for $(2,9,7,12)$. The bold entries give the allocations to the two packets involved in overtaking. Exchanging the user labels in the next block gives a 16-slot period.}\label{tab:global-overtaking}
\begin{tabular}{@{}lrrrrrrrr@{}}\toprule
Slot & 1&2&3&4&5&6&7&8\\\midrule
User 1 symbols &2&4&6&\textbf{6}&\textbf{6}&6&2&4\\
User 2 symbols &7&5&\textbf{3}&\textbf{3}&\textbf{3}&\textbf{3}&7&5\\
User 1 age &3&4&3&4&2&3&4&3\\
User 2 age &4&2&3&4&5&4&5&2\\
Summed age &7&6&6&8&7&7&9&5\\\bottomrule
\end{tabular}
\end{table}

The block costs $55$ and leaves empty buffers and ages $(3,2)$. Exchanging the user labels in the next block restores the initial state after 16 slots, giving a total cost of $110$ and a mean of $55/8$. From any allowed initialization, ignore the earlier packets and use the three startup allocations $(0,7),(7,2),(5,3)$. Both users decode in slot 3. Their updates were generated in slots 2 and 1, respectively, leaving empty buffers and ages $(2,3)$.

Consider the two packets whose allocations are shown in bold. User 2 receives three symbols of packet $P$ in each slot from slot 3 through slot 6. While this transmission is in progress, user 1 starts receiving packet $Q$ in slot 4 and decodes it in slot 5, receiving six symbols in each of these slots. Thus the two transmission windows are $[3,6]$ and $[4,5]$, respectively, and $Q$ strictly overtakes $P$.

\paragraph{Matching converse through a state potential}
For this system, Theorem~\ref{thm:concurrency} gives $\kappa=2$, $\Lambda_2=23/4$, and $\theta=5/8$. Its lower bound is therefore $23/4+(9/12-5/8)=47/8$, which falls short of $55/8$. To obtain a matching bound, we also account for the service already given to unfinished packets.

In Appendix~\ref{app:overtaking}, we establish \eqref{eq:overtaking-converse} by clipping the user ages at five and retaining only packets delivered by $T$ with duration at most four slots. We construct a bounded integer potential $\widehat H(v)$ on the clipped state $v$ such that every transition of the resulting trace after slot four satisfies
\begin{align}
&\widehat H(v')-\widehat H(v)
\le8(\delta'_1+\delta'_2)-55.\label{eq:overtaking-step}
\end{align}
The potential consists of a nine-entry function of the user ages and a separate term for each pending packet. We verify the inequality by bounding how many symbols the transmitter can send within short packet windows. Summing \eqref{eq:overtaking-step} over successive slots cancels all intermediate potential values. Since the potential is bounded, the two endpoint terms give a uniform correction to the accumulated cost. The resulting lower bound agrees in the limit with the average cost of the proposed schedule, establishing \eqref{eq:overtaking-value}.

In fact, equality holds in \eqref{eq:overtaking-step} in every slot of the periodic schedule, as can be seen from the potential values in Appendix~\ref{subsec:overtaking-bound}. Here we apply the argument in Remark~\ref{rem:potential} directly to the clipped physical traces. The proof does not require five to be a sufficient age cap in Theorem~\ref{thm:main}.

Thus a globally optimal schedule can exhibit overtaking. The example leaves open whether every optimal schedule for this system does so.

\FloatBarrier

\section{Conclusion}\label{sec:conclusion}
In this paper, we investigated how to allocate the transmit dimensions among users to minimize the summed average AoI in a noiseless MIMO broadcast channel. Under the subset rank condition, we reduced payload-independent causal linear precoding to raw-symbol scheduling. By reconstructing each user's AoI and the age and remaining size of its unfinished update, we derived a polynomial age cap that preserves the optimum. The minimum cycle mean of the resulting finite graph gives the optimal AoI. We constructed optimal schedules for a family of systems with arbitrarily large minimum packet durations and showed that packet overtaking can occur in a globally optimal two-user schedule. For a fixed number of users, we can compute an optimal schedule in time polynomial in the numerical system parameters. When $K$ varies, a period polynomial in the numerical system parameters and the inverse accuracy suffices for near-optimality. Given an $H$-slot trace of average cost $v$ satisfying the conditions in Section~\ref{sec:recovery}, we can construct in polynomial time a periodic schedule with summed average AoI at most $v+O(1/H)$. How to find a near-optimal trace efficiently for general $K$ remains open.

\FloatBarrier
\appendix
\section*{Appendix}
\appendixsection{Exact Decoding and Selection of Receive Rows}\label{app:decoding}
In the converse, we keep the encoder fixed and reveal all initial symbols to the users. This can only shrink each user's set of consistent assignments, so every previously decodable packet remains decodable. We derive a criterion for exact recovery under this normalization for any initial side information allowed in Section~\ref{sec:model-channel}. Fix a user $k$, a generation slot $\ell$, a horizon $t\ge\ell$, and the channel and precoding histories. After subtracting the contributions of the initial symbols, let $\bm{Z}_k(t)$ denote the stacked observations of user $k$ through slot $t$. Then
\begin{align}
&\bm{Z}_k(t)=\bm{A}_{k,\ell}(t)\bm{W}_{k,\ell}
+\bm{D}_{k,\ell}(t)\bm{U}_{k,\ell}(t).\notag
\end{align}
Here $\bm{U}_{k,\ell}(t)$ stacks all other positive-generation packets through slot $t$, including those intended for user $k$. Define the packet blocks by
\begin{align}
&\bm{L}_{k;i,j}(t)=
\begin{bmatrix}\bm{H}_k(1)\bm{V}_{i,j}(1)\\ \vdots\\ \bm{H}_k(t)\bm{V}_{i,j}(t)\end{bmatrix},\qquad \bm{A}_{k,\ell}(t)=\bm{L}_{k;k,\ell}(t), \notag
\end{align}
with $\bm{V}_{i,j}(s)=0$ for $s<j$. The matrix $\bm{D}_{k,\ell}(t)$ concatenates the remaining blocks in the order of the corresponding packets in $\bm{U}_{k,\ell}(t)$. All unknown positive-generation symbols range freely over their joint Cartesian product alphabet.

\begin{proposition}[Exact recovery with known initial symbols]\label{prop:exact-rank}
In the normalized system, the candidate-set decoding condition is equivalent to
\begin{align}
&\operatorname{rank}[\bm{A}_{k,\ell}(t)\ \bm{D}_{k,\ell}(t)]
-\operatorname{rank}\bm{D}_{k,\ell}(t)=B.\label{eq:app-rank-criterion}
\end{align}
Equivalently, there is a decoding matrix $\bm{T}_{k,\ell}(t)\in\Fb^{B\times Nt}$ such that
\begin{align}
&\bm{T}_{k,\ell}(t)\bm{A}_{k,\ell}(t)=\bm{I}_B,\qquad \bm{T}_{k,\ell}(t)\bm{D}_{k,\ell}(t)=\bm{0}. \label{eq:app-linear-decoder}
\end{align}
Here $\bm{I}_B$ is the $B\times B$ identity matrix. The decoded packet is then $\bm{T}_{k,\ell}(t)\bm{Z}_k(t)$.
\end{proposition}
\begin{proof}
Two assignments give the same observations precisely when their differences satisfy
\begin{align}
&\bm{A}_{k,\ell}(t)\bm a+\bm{D}_{k,\ell}(t)\bm b=\bm0.\notag
\end{align}
Since the packet symbols can take arbitrary values, the desired packet is uniquely determined if and only if this equality implies $\bm a=\bm0$. In other words, the mapping from $\bm a$ to $\bm{A}_{k,\ell}(t)\bm a$ must be one-to-one modulo the column space of $\bm{D}_{k,\ell}(t)$. The image in this quotient space has dimension equal to the rank difference in \eqref{eq:app-rank-criterion}. Since the domain has dimension $B$, the map is injective exactly when this difference equals $B$.

Under this condition, the rule $\bm{A}_{k,\ell}(t)\bm a+\bm{D}_{k,\ell}(t)\bm b\mapsto\bm a$ defines a linear map on the sum of the two column spaces. Extending this map to the entire observation space gives \eqref{eq:app-linear-decoder}. Conversely, applying the decoding matrix to the difference of two identical observations yields $\bm a=\bm0$.
\end{proof}
Once we fix the channel and precoding matrices, the rank difference is the same for all packet assignments. Thus either the user can recover the packet for every assignment or it cannot recover it for any assignment. This is the property used in Corollary~\ref{coro:dominance}. If there are no other packets, we take the rank of the empty matrix to be zero.

\begin{lemma}[Receive row selection]\label{lem:row-selection}
Fix a slot and omit $t$. For nonnegative integers $u_1,\ldots,u_K$, one can select $u_k$ rows from each $\bm H_k$ so that all selected rows are linearly independent over $\Fb$ if and only if
\begin{align}
&\sum_{k\in\mathcal S}u_k\leq\operatorname{rank}\bm H_{\mathcal S}
\qquad\text{for every nonempty }\mathcal S\subseteq[K].\label{eq:row-quotas}
\end{align}
\end{lemma}
\begin{proof}
Necessity follows by considering the rows selected for the users in $\mathcal S$. For sufficiency, we follow the vector-space proof of Rado's independent transversal theorem~\cite{rado1942}. For each user, we make $u_k$ labeled copies of the row set of $\bm H_k$, one for each symbol to be sent to the user. Denote these sets by $E_1,\ldots,E_L$, where $L=\sum_k u_k$. For $J\subseteq[L]$, let $V_J=\operatorname{span}(\bigcup_{i\in J}E_i)$ and let $\mathcal S_J$ be the set of users represented in $J$. When $J\ne\varnothing$, it follows from~\eqref{eq:row-quotas} that
\begin{align}
&\dim V_J=\operatorname{rank}\bm H_{\mathcal S_J}
\geq\sum_{k\in\mathcal S_J}u_k\geq |J|.\notag
\end{align}

We show by induction on $L$ that any family of vector sets satisfying $\dim V_J\geq |J|$ for every $J$ admits linearly independent representatives, one from each set. The cases $L=0,1$ are immediate. First suppose that $\dim V_J=|J|$ for some nonempty proper subset $J\subset[L]$. By induction, we can choose representatives for $J$ that form a basis of $V_J$. Project the remaining sets onto the quotient by $V_J$. For any $I\subseteq[L]\setminus J$, the images of the sets indexed by $I$ span a space of dimension
\begin{align}
&\dim V_{I\cup J}-\dim V_J\geq |I\cup J|-|J|=|I|.\notag
\end{align}
Thus, by induction, we can select linearly independent representatives of the remaining sets in the quotient space. Lifting each representative to its original set and adjoining the chosen basis of $V_J$ gives the desired set of linearly independent rows.

It remains to consider the case where every nonempty proper subset $J$ satisfies $\dim V_J\geq |J|+1$. In this case, we choose any nonzero vector in $E_L$ and project the first $L-1$ sets onto the quotient by its span. Each subfamily loses at most one dimension, so the projected sets still satisfy the induction hypothesis. We lift the resulting representatives and adjoin the chosen vector. In both cases, linear independence ensures that no row is chosen twice from different copies of the same row set.
\end{proof}

\appendixsection{{Age-Cap Construction}}\label{app:age-cap}
{Recall the baseline bounds and core thresholds defined in Section~\ref{sec:core} and the quantities $T_{\mathrm{u}}$ and $S_{\mathrm{lb}}$ in \eqref{eqn:s-a-rep-1}.} To ensure that returning to a core state by replay costs no more in excess age than the excursion it replaces, we define the required excess cost, the corresponding rise in age, and the age cap, respectively, as
\begin{align}
&E_{\mathrm{req}}:=\frac{K}{2}A_{\mathrm{core}}(A_{\mathrm{core}}-1)-A_{\mathrm{core}}+S_{\mathrm{out}}-S_{\mathrm{lb}}, \notag\\*
&R_{\mathrm{exc}}:=\min\left\{z\in\Zb:z\geq A_{\mathrm{core}},\frac{z(z-1)}{2}\geq E_{\mathrm{req}}\right\}, \notag\\*
&A_{\mathrm{cap}}:=A_{\mathrm{core}}+R_{\mathrm{exc}}-1. \notag
\end{align}
Here $A_{\mathrm{core}}$ slots suffice to reconstruct a core state. By Lemma~\ref{lemma:excursion}, for $\lambda\leq S_{\mathrm{out}}$, an excursion beyond the cap between consecutive core visits incurs at least as much excess cost as this reconstruction. Thus, given $(K,M,N,B)$, we can determine the cap before constructing the graph. With $V=|\Vc_{A_{\mathrm{cap}}}|$, the boundary correction in the finite-horizon converse is
\begin{align}
&E_{\mathrm{bd}}:=S_{\mathrm{out}}A_{\mathrm{core}}+(S_{\mathrm{out}}-S_{\mathrm{lb}})V.\notag
\end{align}

The two baseline bounds satisfy
\begin{align}
&\overline{\Delta}_{\mathrm{ser}}-KT_{\mathrm{u}}=\frac{K}{2}(KT_{\mathrm{u}}-1)\geq 0,\qquad\overline{\Delta}_{\mathrm{batch}}-KT_{\mathrm{u}}=\frac{K}{2}(3T_{\mathrm{batch}}-1-2T_{\mathrm{u}})\geq 0. \notag
\end{align}
It follows that $A_{\mathrm{core}}=S_{\mathrm{core}}-(K-1)T_{\mathrm{u}}\geq T_{\mathrm{u}}\geq 1$. Applying (\ref{eqn:s-a-rep-2}) to either periodic baseline after startup gives $S_{\mathrm{lb}}\leq \overline{\Delta}_{\mathrm{base}}$ and hence $S_{\mathrm{out}}-S_{\mathrm{lb}}\geq 1$. We thus obtain
\begin{align}
&E_{\mathrm{req}}\geq \frac{A_{\mathrm{core}}(A_{\mathrm{core}}-3)}{2}+S_{\mathrm{out}}-S_{\mathrm{lb}}\geq 0,\notag
\end{align}
where $A_{\mathrm{core}}(A_{\mathrm{core}}-3)/2\geq -1$ for every positive integer $A_{\mathrm{core}}$. Both $R_{\mathrm{exc}}$ and $A_{\mathrm{cap}}$ are therefore finite, and $A_{\mathrm{cap}}\geq 2A_{\mathrm{core}}-1$. Solving the quadratic inequality in the definition of the age-rise threshold gives
\begin{align}
&R_{\mathrm{exc}}=\max\left\{A_{\mathrm{core}},\left\lceil\frac{1+\sqrt{1+8E_{\mathrm{req}}}}{2}\right\rceil\right\}.\notag
\end{align}
The choice $S_{\mathrm{out}}=S_{\mathrm{core}}+1$ ensures $\overline{\Delta}_{\mathrm{base}}<S_{\mathrm{out}}$ even when $\overline{\Delta}_{\mathrm{base}}$ is an integer.

\subsection{{Baselines in the Finite-State Graph}}\label{app:baseline-inclusion}
Consider the schedule in Lemma~\ref{lemma:baseline} with the smaller upper bound on the summed average AoI. We show that its peak individual age is within the cap specified in Appendix~\ref{app:age-cap}. We can then use this schedule to establish the existence of a cycle in $\Gc_{A_{\mathrm{cap}}}$ and to bound the minimum cycle mean from above.

If $\overline{\Delta}_{\mathrm{base}}=\overline{\Delta}_{\mathrm{ser}}$, then $S_{\mathrm{core}}\geq \overline{\Delta}_{\mathrm{ser}}$ implies
\begin{align}
&2A_{\mathrm{core}}-(K+1)T_{\mathrm{u}}\geq (K^2-K+1)T_{\mathrm{u}}-K=(K^2-K+1)(T_{\mathrm{u}}-1)+(K-1)^2\geq 0. \notag
\end{align}
Thus the peak individual age $(K+1)T_{\mathrm{u}}-1$ of the serial schedule is at most $2A_{\mathrm{core}}-1\leq A_{\mathrm{cap}}$.

If $\overline{\Delta}_{\mathrm{base}}=\overline{\Delta}_{\mathrm{batch}}$, then
\begin{align}
&2A_{\mathrm{core}}-2T_{\mathrm{batch}}\geq (3K-2)(T_{\mathrm{batch}}-T_{\mathrm{u}})+K(T_{\mathrm{u}}-1)\geq 0,\notag
\end{align}
so the peak individual age of the batch schedule is bounded by $2T_{\mathrm{batch}}-1$, which is at most $A_{\mathrm{cap}}$.

After initialization, the states of the selected periodic schedule satisfy the local constraints as well as (\ref{eqn:s-a-rep-2}). They therefore form a closed walk in $\Gc_{A_{\mathrm{cap}}}$ of mean at most $\overline{\Delta}_{\mathrm{base}}$. Decomposing the walk into simple cycles, we obtain at least one cycle whose mean is no greater than that of the walk. Since each edge costs at least $S_{\mathrm{lb}}$,
\begin{align}
&S_{\mathrm{lb}}\leq \lambda_{A_{\mathrm{cap}}}\leq \overline{\Delta}_{\mathrm{base}}<S_{\mathrm{out}}.\notag
\end{align}
Thus the graph contains a cycle and its minimum cycle mean satisfies the baseline bound. This argument does not presuppose the existence of an optimal policy for the original system.

\subsection{{Polynomial Bound on the Age Cap}}\label{app:polynomial-cap}
\begin{proof}
Since $S_{\mathrm{out}}={A_{\mathrm{core}}}+(K-1)T_{\mathrm{u}}+1$ and $S_{\mathrm{lb}}\ge KT_{\mathrm{u}}$,
\begin{align}
&S_{\mathrm{out}}-S_{\mathrm{lb}}\le {A_{\mathrm{core}}}-T_{\mathrm{u}}+1\le {A_{\mathrm{core}}},\qquad E_{\mathrm{req}}\le\frac K2{A_{\mathrm{core}}}({A_{\mathrm{core}}}-1). \notag
\end{align}
Let $z=\lceil\sqrt K\,{A_{\mathrm{core}}}\rceil$. Then $z\ge {A_{\mathrm{core}}}$ and
\begin{align}
&z(z-1)\ge K {A_{\mathrm{core}}}^2-\sqrt K\,{A_{\mathrm{core}}}\ge K {A_{\mathrm{core}}}({A_{\mathrm{core}}}-1),\notag
\end{align}
so $R_{\mathrm{exc}}\le z$. Thus $A_{\mathrm{cap}}={A_{\mathrm{core}}}+R_{\mathrm{exc}}-1\le(1+\sqrt K){A_{\mathrm{core}}}$. The serial baseline gives
\begin{align}
&{A_{\mathrm{core}}}=\lceil\overline\Delta_{\mathrm{base}}\rceil-(K-1)T_{\mathrm{u}}
\le\left\lceil\frac{(K^2+2)T_{\mathrm{u}}-K}{2}\right\rceil,\notag
\end{align}
which completes the proof of the polynomial bound.
\end{proof}

\appendixsection{{Cyclic Schedule Construction}}\label{app:cyclic-constructions}
\subsection{{Cyclic Flow Certificate}}\label{app:cyclic-flow}
We use a cyclic packet-window flow to check whether a balanced sequence of deliveries is feasible with minimum packet durations. Suppose $B>C_{\mathrm{u}}$ and let
\begin{align}
&\kappa=\lfloor KB/C_{\mathrm{tot}}\rfloor,\qquad T_{\mathrm{cyc}}:=\frac{B}{\gcd(B,C_{\mathrm{tot}})}
\left\lceil\frac{T_{\mathrm{u}}\gcd(B,C_{\mathrm{tot}})}{B}\right\rceil,\qquad J_{\mathrm{cyc}}:=\frac{C_{\mathrm{tot}}T_{\mathrm{cyc}}}{B}. \notag
\end{align}
We use a base period of $T_{\mathrm{cyc}}$ slots and schedule $J_{\mathrm{cyc}}$ packet types in each base period. Both quantities are integers, with $T_{\mathrm{u}}\le T_{\mathrm{cyc}}<T_{\mathrm{u}}+B/\gcd(B,C_{\mathrm{tot}})\le2B$ and $J_{\mathrm{cyc}}<2C_{\mathrm{tot}}$. Indexing the packets by $n\in\mathbb Z$, we choose the delivery slot, generation slot, and intended user of each packet, respectively, as follows.
\begin{align}
&d_n=\lfloor nB/C_{\mathrm{tot}}\rfloor,\qquad g_n=d_n-T_{\mathrm{u}}+1,\qquad k_n=1+(n\bmod K). \notag
\end{align}
Then $d_{n+J_{\mathrm{cyc}}}=d_n+T_{\mathrm{cyc}}$. Since increasing $n$ by $K$ adds $KB/C_{\mathrm{tot}}$ inside the floor, $d_{n+K}-d_n\in\{\kappa,\kappa+1\}$. Thus, for $\kappa\ge T_{\mathrm{u}}$, successive windows for the same user are disjoint. To realize the prescribed generation and delivery slots, we reserve service at both ends of each window. For $n\in[0:{J_{\mathrm{cyc}}}-1]$, connect the packet node to the ${T_{\mathrm{u}}}$ slot residues of $[g_n:d_n]$ modulo ${T_{\mathrm{cyc}}}$. Reserve one symbol at each endpoint. These residues are distinct since ${T_{\mathrm{u}}}\ge2$ and ${T_{\mathrm{cyc}}}\ge {T_{\mathrm{u}}}$. Set $r_{nt}=1$ at either endpoint and zero elsewhere, and let $R_t=\sum_n r_{nt}$. If $R_t>{C_{\mathrm{tot}}}$ at any residue, the test fails. Otherwise the residual network is
\begin{align}
&\begin{array}{c|c}
\text{arc}&\text{capacity}\\\hline
\text{source}\to n&B-2\\
n\to t\ \ (t\in[g_n:d_n]\bmod {T_{\mathrm{cyc}}})&{C_{\mathrm{u}}}-r_{nt}\\
t\to\text{sink}&{C_{\mathrm{tot}}}-R_t.
\end{array}\notag
\end{align}
The test succeeds if the maximum flow equals ${J_{\mathrm{cyc}}}(B-2)$. The construction in Section~\ref{sec:pac-win-thm} takes at most $J_{\mathrm{cyc}}(B-2)$ unit augmentations, since this is the total capacity out of the source. Together with the two reserved symbols, the flow then supplies all the symbols of each packet within its window.

\begin{proof}
When the test succeeds, the integrality of the capacities allows us to choose an integral maximum flow. Restoring the reserved symbols, we see that each packet receives exactly $B$ symbols and at most ${C_{\mathrm{u}}}$ symbols in any slot. In particular, the first and last slots of its window both carry symbols of the packet. Since ${J_{\mathrm{cyc}}}B={C_{\mathrm{tot}}}{T_{\mathrm{cyc}}}$, the residual supply equals the sum of the residual slot capacities. Thus every slot carries exactly ${C_{\mathrm{tot}}}$ symbols.

For each packet type, we assign the service at each residue to the unique corresponding slot in $[g_n:d_n]$. To obtain the next copy of this allocation, we advance by ${T_{\mathrm{cyc}}}$ slots and ${J_{\mathrm{cyc}}}$ packet indices. Since the windows of a given user are disjoint, the per-packet limit also enforces the per-user limit. Each packet has duration ${T_{\mathrm{u}}}$, and successive deliveries to a user are either $\kappa$ or $\kappa+1$ slots apart. Thus all three conditions for equality in Theorem~\ref{prop:cycle-defects} hold. After $K/\gcd(K,{J_{\mathrm{cyc}}})$ base periods, the user labels also repeat. By periodicity, each user's AoI and the age and remaining size of its unfinished packet, if any, return to their initial values. This proves \eqref{eq:cyclic-period} and the claimed optimal value.

For initialization, we omit the service of packets generated at or before time zero. We keep all subsequent packets and their allocations unchanged, so all capacity constraints are satisfied. As soon as a user receives its first retained packet, its age agrees with that in the cyclic schedule. The finite initialization therefore has no effect on the summed average AoI. Since ${T_{\mathrm{cyc}}}<2B$, ${J_{\mathrm{cyc}}}<2{C_{\mathrm{tot}}}$, and ${T_{\mathrm{u}}}\le B$, the network has the stated size. Both finding an integral maximum flow and writing out at most $KP$ allocations take polynomial time in the numerical system parameters.
\end{proof}

\subsection{{Multistage Optimal Family}}\label{app:multistage-proof}
\begin{proof}
Measure service in bundles of $d$ symbols. Let ${T_{\mathrm{cyc}}}=2{T_{\mathrm{u}}}-1$ and consider four packet types with completion slots $d_n=\lfloor n{T_{\mathrm{cyc}}}/4\rfloor$, $n=0,1,2,3$, and circular windows of length ${T_{\mathrm{u}}}$. Assigning two bundles to each active packet per slot gives each packet one extra bundle and overloads exactly the slots covered by three windows. We show how to remove one bundle per packet to meet all slot constraints.

If ${T_{\mathrm{cyc}}}=4h+1$, then $h\ge1$, ${T_{\mathrm{u}}}=2h+1$, and the four completions are $0,h,2h,3h$. The circular windows are
\begin{align}
&\begin{array}{c|l}
0&[2h+1:4h]\cup\{0\}\\
1&[3h+1:4h]\cup[0:h]\\
2&[0:2h]\\
3&[h:3h].
\end{array}\notag
\end{align}
At residues $0$ and $h$, three windows overlap. The active sets are $\{0,1,2\}$ and $\{1,2,3\}$, respectively. Every other residue lies in two windows. At residue $0$, allocate one bundle each to packets $0,1$. At residue $h$, do the same for packets $2,3$.

If ${T_{\mathrm{cyc}}}=4h+3$, then $h\ge0$, ${T_{\mathrm{u}}}=2h+2$, and the completions are $0,h,2h+1,3h+2$. The windows are
\begin{align}
&\begin{array}{c|l}
0&[2h+2:4h+2]\cup\{0\}\\
1&[3h+2:4h+2]\cup[0:h]\\
2&[0:2h+1]\\
3&[h+1:3h+2].
\end{array}\notag
\end{align}
Three windows overlap at residues $0$ and $3h+2$, with active sets $\{0,1,2\}$ and $\{0,1,3\}$, respectively. Allocate one bundle each to packets $1,2$ at residue $0$ and to packets $0,3$ at residue $3h+2$. This construction also applies when $h=0$.

In either case, each packet receives $2{T_{\mathrm{u}}}-1$ bundles in ${T_{\mathrm{u}}}$ slots, with positive allocations in the first and last slots. Each slot carries four bundles, at most two of which go to any one packet. Since $K\ge3$ and $3(2{T_{\mathrm{u}}}-1)\ge4{T_{\mathrm{u}}}$, we have $\kappa\ge {T_{\mathrm{u}}}$. Hence, assigning packets to users cyclically gives disjoint windows for each user. Multiply the bundle counts by $d$ and subtract one reserved symbol at each endpoint of each window. The remaining allocations give an integral flow of value $4(B-2)$ in the residual network of Theorem~\ref{thm:cyclic-flow}. The equality conditions give \eqref{eq:multistage-value}. The user labels repeat after $K/\gcd(K,4)$ base periods, which gives the stated period.
\end{proof}

\paragraph{A concrete allocation}
Consider the system with $(K,M,N,B)=(3,4,2,5)$. Here ${T_{\mathrm{u}}}=\kappa=3$ and $\Dstar=66/5$. The rows of the following allocation correspond to slots of the five-slot base period and the columns to packet types.
\begin{align}
&\begin{array}{c|rrrr}
\text{slot residue}&0&1&2&3\\\hline
0&1&1&2&0\\
1&0&2&1&1\\
2&0&0&2&2\\
3&2&0&0&2\\
4&2&2&0&0
\end{array}\notag
\end{align}
Each column sums to five, so every packet is delivered, and each row sums to four, so every slot is fully utilized. We repeat the allocation as in Theorem~\ref{thm:cyclic-flow} and assign the packets in turn to the three users. The four packet types repeat three times in the 15-slot labeled period, so each user receives four packets. For example, $d_n=\lfloor 5n/4\rfloor$ gives delivery slots $0,3,7,11,15$ for user~1. For each user, the four intervals are of length three or four and sum to 15, so one has length three and the other three have length four. Since each delivery resets the age to three, each user's average AoI is
\begin{align}
&\frac{(3+4+5)+3(3+4+5+6)}{15}=\frac{22}{5}.\notag
\end{align}
The summed average AoI is therefore $66/5$, attaining the lower bound.

\appendixsection{Converse for the Overtaking Example}\label{app:overtaking}
\subsection{Clipped State and Potential}\label{subsec:overtaking-state}
Consider a normal-form trace of length $T$ starting with unit ages and empty buffers, as in Proposition~\ref{prop:overtaking}. We prove \eqref{eq:overtaking-step} by first bounding the change in the contribution of each unfinished packet and then combining the two bounds using the limit of nine symbols per slot.

Clip each user's age at five. Retain only service to packets delivered by $T$ with duration at most four. In particular, delete all service to discarded packets and to packets still pending at $T$. A delivery of duration at least five gives clipped age five, as does the older timestamp it replaces. Thus the deletion preserves the clipped ages in every slot. We use the clipped ages below and reserve $C_T$ for the original cost.

At the end of slot $t\ge4$, denote the sorted user ages in state $v$ by $ab$, where $a\le b$. For a user of age $\delta$, let $\tau$ be the age of its pending packet and $x=12-w$ the number of symbols already allocated to it. This packet must finish in a later slot with duration at most four. Hence $1\le\tau\le\min\{3,\delta-1\}$ and $x\le\min\{11,7\tau\}$. Set $x=0$ for an empty buffer. If $\delta<5$, the last delivered packet was generated in slot $t-\delta+1\ge1$. All service to that packet and to the fresher pending packet falls within the last $\delta$ slots, so $12+x\le7\delta$. In particular, $x\le2$ at age two and $x\le9$ at age three. No packet can finish in one slot. From slot two on, $22$ is also impossible, since two packets of duration two would require $24>2\cdot9$ symbols in two slots. This leaves nine age pairs.

For a transition $ab\to cd$, we seek a potential whose increase is at most $g_{cd}:=8(c+d)-55$. Two states with the same age pair may differ in how close each user is to decoding its next packet. We therefore give each pending packet a credit $F_k$ and set
\begin{align}
&\widehat H(v)=h_{ab}+F_1+F_2.\notag
\end{align}
The second column of \eqref{eq:overtaking-joint-table} gives $h_{ab}$. Appendix~\ref{subsec:overtaking-bound} shows how equality along the proposed schedule determines the offsets for its visited age pairs. Write $L_j(x)=\max\{x-j,0\}$. The credit is zero for an empty buffer and otherwise is given by
\begin{align}
&\begin{array}{c|l}
(\delta,\tau)&F_{\delta,\tau}(x)\\\hline
(2,1)&x\\
(3,\tau)&L_2(x)\\
(4,1)&L_2(x)+2\cdot\ind\{x\ge5\}\\
(4,2)&L_4(x)+2\cdot\ind\{x\ge8\}\\
(4,3)&L_4(x)\\
(5,\tau)&L_{2(\tau-1)}(x).
\end{array}\label{eq:overtaking-packet-table}
\end{align}

\subsection{One-Step Inequality}\label{subsec:overtaking-converse}
\emph{One user.} Suppose a user receives $u\le7$ symbols and its age changes from $\delta$ to $\delta'$. Put $q=L_2(u)$ if $\delta=2$ and $q=u$ otherwise. Each entry $(p,m)$ in the table below means that $u\ge m$ and the credit change $\Delta F=F'-F$ satisfies the indicated bound. A dot denotes an impossible transition.
\begin{align}
&\Delta F\le q-p+2\cdot\ind\{\delta=4,\ \delta'=3,\ u\ge5\}.\notag\\
&\begin{array}{c|cccc}
\delta\backslash\delta'&2&3&4&5\\\hline
2&\cdot&(0,0)&\cdot&\cdot\\
3&(10,5)&(10,3)&(0,0)&\cdot\\
4,5&(12,5)&(10,1)&(8,1)&(0,0)
\end{array}\label{eq:overtaking-local-table}
\end{align}
By \eqref{eq:overtaking-packet-table}, $0\le F\le x$. A delivery requires $1\le w\le u$, resets the age to $\tau+1$, and leaves at most $u-w$ symbols for a new packet. Thus $\Delta F\le u-(w+F)$. Since $w\le7$, we have $x\ge5$. Substituting $w=12-x$ in \eqref{eq:overtaking-packet-table} gives $w+F=12,10,8$ for resets to $2,3,4$, respectively, with two exceptions. For $3\to2$ it is $10$. For $4\to3$ it is $8+2\cdot\ind\{w\le4\}$, which equals ten whenever $u\le4$. This accounts for the extra two units in \eqref{eq:overtaking-local-table}. If $\tau=1$, then $x\le7$ gives $w\ge5$. Also, $12+x\le7\delta$ gives $w\ge10$ at age two and $w\ge3$ at age three. In particular, a user of age two cannot decode in the next slot.

Without a delivery, $\delta'=\min\{\delta+1,5\}$. Discarding removes the old credit, and a fresh packet earns at most $q$. If the pending packet is carried over, $2\to3$ gives $\Delta F=L_2(x+u)-x\le L_2(u)$. For $\delta'=5$, the old credit is at least $L_{2\tau}(x)$ and the new one is $L_{2\tau}(x+u)$, so $\Delta F\le u$.

For $3\to4$, we need a sharper bound below. A carried packet has old credit $L_2(x)$ and new credit $L_4(x+u)+2\cdot\ind\{\tau=1,\ x+u\ge8\}$. The latter is at most $L_2(x+u)$, giving $\Delta F\le u$. Also, $L_4(x+u)\le L_2(x)+L_2(u)$, since $x+u-4=(x-2)+(u-2)$. Hence
\begin{align}
&\Delta F\le L_2(u)+2\cdot\ind\{\tau=1,\ x+u\ge8\},\notag
\end{align}
with $\ind\{u\ge5\}$ replacing the indicator for a fresh start.

\emph{Combining the two users.} We first consider three cases in which the service available over the preceding slots further restricts the two local transitions.

\emph{Entering $23$.} Suppose the pair at the end of slot $t+1$ is $23$. If either user had age two at $t$, two packets of duration two would have been delivered in consecutive slots. Their windows are $[t-1,t]$ and $[t,t+1]$. Only one of the two packets can receive service in each outer slot, so together they can receive at most $7+9+7=23<24$ symbols. Thus neither preceding age is two. Since age three could arise without delivery only from age two, both users must decode in slot $t+1$.

If either preceding age were three, the last packet delivered to that user would have been generated in slot $t-2$. The two new packets were generated in slots $t-1$ and $t$. These three packets require $36$ symbols, but only the first can receive service in slot $t-2$, giving at most $7+3\cdot9=34$. A preceding pair $44$ would require four packets in five slots, whereas $48>5\cdot9$. Thus only $45$ and $55$ can precede $23$.

\emph{Leaving $23$ or $33$.} Both last deliveries and all pending service fit in the last three slots, so $24+x_1+x_2\le27$. Each pending packet has therefore received at most three symbols. Completing it in the next slot would require at least $12-3=9$ more symbols, exceeding the per-user limit of seven. Hence $23$ leads only to $34$ and $33$ only to $44$. For $23\to34$, label the user of age two as user 1. Then $L_2(u_1)+u_2=\max\{u_2,u_1+u_2-2\}\le7$, giving $\Delta\widehat H\le7+h_{34}-h_{23}=1$. For $33\to44$, the extra two units in the sharper bound for $3\to4$ require $u_k\ge5$ since $x_k\le3$. At most one user qualifies. If both users receive at least two symbols, $\sum_k L_2(u_k)\le9-4=5$. Otherwise the sum is at most $7-2=5$. Thus $\Delta\widehat H\le5+2+h_{44}-h_{33}=9$.

\emph{From $34$ or $35$ to $24$.} In either case $h_{24}-h_{ab}=-2$. With two deliveries, the user of age three must reset to two, since its pending packet has age at most two. The other user resets to four. In \eqref{eq:overtaking-local-table}, the two values of $p$ are therefore $10$ and $8$, and neither transition earns the extra two units. Since $u_1+u_2\le9$, we obtain $\Delta\widehat H\le9-10-8-2=-11$. With only one delivery, the user of age four or five, say user 1, must reset to two. Hence $u_1\ge5$ and $u_2\le4$ for the transition $3\to4$. A fresh start by user 2 earns no extra credit. If user 2 carries a packet with $\tau_2=1$, both packets were generated in the preceding slot, so $12+x_2+u_2\le18$ and $x_2+u_2<8$. Thus neither indicator contributes. Since $u_1+L_2(u_2)=\max\{u_1,u_1+u_2-2\}\le7$, we obtain $\Delta\widehat H\le7-12-2=-7$.

\emph{The joint bound.} For each remaining entry, label the users so that their initial ages are $a,b$ in that order. Match $a,b$ to $c,d$ in both orders. Discard a matching if either local entry in \eqref{eq:overtaking-local-table} is missing or $m_1+m_2>9$. For each remaining matching, adding the two local bounds gives
\begin{align}
&\Delta\widehat H\le h_{cd}-h_{ab}+s-p_1-p_2+2e.\notag
\end{align}
Here $s$ bounds $q_1+q_2$. Take $s=9$ for $a>2$ and $s=7$ for $a=2$, since in the latter case $q_1+q_2=\max\{u_2,u_1+u_2-2\}\le7$. At most one user can receive five or more symbols. Thus we set $e=1$ if one user has $4\to3$ and the other has $m\le4$, and $e=0$ otherwise.

For each entry there are at most two matchings to check. If both matchings remain, take the larger bound. For example, for $34\to34$, the matching $3\to3$, $4\to4$ gives $9-10-8=-9$. The matching $3\to4$, $4\to3$ gives $9-10+2=1$, so the entry is $1$. For $45\to23$, both matchings give $9-12-10=-13$ for the credit change, since the reset to two requires at least five symbols. Adding $h_{23}-h_{45}=-2$ gives $-15$. The entry in row $ab$ and column $cd$ bounds $\Delta\widehat H$ for that transition. Dots mark excluded transitions.
\begingroup\setlength{\arraycolsep}{4pt}
\begin{align}
&\begin{array}{c|r|rrrrrrrrr}
ab&h_{ab}&23&24&25&33&34&35&44&45&55\\\hline
23&-2&\cdot&\cdot&\cdot&\cdot&1&\cdot&\cdot&\cdot&\cdot\\
24&-10&\cdot&\cdot&\cdot&-7&1&9&\cdot&\cdot&\cdot\\
25&-10&\cdot&\cdot&\cdot&-9&1&9&\cdot&\cdot&\cdot\\
33&-16&\cdot&\cdot&\cdot&\cdot&\cdot&\cdot&9&\cdot&\cdot\\
34&-8&\cdot&-7&-3&-17&1&-1&-5&17&\cdot\\
35&-8&\cdot&-7&-3&-19&-1&-1&-5&17&\cdot\\
44&-14&\cdot&-7&1&-11&-1&7&-7&15&23\\
45&0&-15&-21&-13&-25&-15&-7&-21&1&9\\
55&0&-15&-21&-13&-27&-17&-9&-21&1&9\\\hline
\multicolumn{2}{c|}{g_{cd}}&-15&-7&1&-7&1&9&9&17&25
\end{array}\label{eq:overtaking-joint-table}
\end{align}
\endgroup
Each column maximum equals $g_{cd}$ except for $cd=55$, where $23<25$. This proves \eqref{eq:overtaking-step}.

\subsection{Finite-Horizon Bound and Equality}\label{subsec:overtaking-bound}
For $\tau=1$, $F\le x\le7$, and otherwise $F\le L_2(x)\le9$. Thus $-16\le\widehat H\le18$. Write $\widehat H_t$ for the potential at the end of slot $t$. Slot one costs four and each later slot at least five since $22$ is impossible. Thus the first four slots cost at least $19$. Clipping cannot increase cost. Summing \eqref{eq:overtaking-step} from slot five through $T\ge4$ and using $\widehat H_T-\widehat H_4\ge-34$ gives
\begin{align}
&C_T\ge19+\frac{55(T-4)-34}{8}=\frac{55T}{8}-\frac{51}{4}.\notag
\end{align}
For $T<4$, $C_T\ge5T-1>55T/8-13$. This proves \eqref{eq:overtaking-converse}. Proposition~\ref{prop:normal-form}, Corollary~\ref{coro:dominance} and \eqref{eqn:domin-3} give $\Dstar\ge55/8$.

To check equality, consider the periodic schedule in Table~\ref{tab:global-overtaking} without truncating it at a finite horizon. All its packets are delivered within four slots. The block starts at $23$ with empty buffers, so $\widehat H_0=h_{23}=-2$ when we number the slots within the block. For example, after slot 1 the two pending packets have received two and seven symbols, respectively. Their credits are $L_2(2)=0$ and $L_2(7)+2=7$. Substituting the remaining allocations in \eqref{eq:overtaking-packet-table} gives
\begingroup\setlength{\arraycolsep}{4pt}
\begin{align}
&\begin{array}{c|rrrrrrrr}
t&1&2&3&4&5&6&7&8\\\hline
cd&34&24&33&44&25&34&45&23\\
F_1+F_2&7&2&1&8&5&4&13&0\\
\widehat H_t&-1&-8&-15&-6&-5&-4&13&-2\\
\Delta\widehat H&1&-7&-7&9&1&1&17&-15
\end{array}\notag
\end{align}
\endgroup
Each increment equals $8(c+d)-55$. Exchanging users leaves the potential unchanged, and no age exceeds five. Thus equality holds throughout the 16-slot period and the schedule attains $55/8$.

The offsets can also be read from this calculation. Once $h_{23}$ is fixed, equality along the block determines the offsets for the seven visited pairs. For the two unvisited pairs, we choose $h_{35}$ and $h_{55}$ to make the upper bounds for $24\to35$ and $55\to23$ equal to $g_{35}$ and $g_{23}$, respectively. This gives $h_{35}=-10+9-7=-8$ and $h_{55}=-2+15-13=0$.

\section*{Acknowledgment}
\addcontentsline{toc}{section}{Acknowledgment}
\noindent\emph{Generative-AI use disclosure.} The authors used OpenAI Codex (GPT-6 Astra, Ultra mode) primarily to check proofs and refine the exposition. The system also assisted in finding the globally optimal packet-overtaking example and developing its converse proof. The authors independently verified the mathematical statements, proofs, and references and take full responsibility for the contents of the manuscript.

\let\originalbibsection\bibsection
\renewcommand{\bibsection}{\originalbibsection\addcontentsline{toc}{section}{\refname}}
\bibliographystyle{IEEEtran}
\bibliography{ref}

\end{document}